\pdfoutput=1
\documentclass[10pt]{article}

\usepackage[accepted]{icml2027}

\usepackage[utf8]{inputenc}
\usepackage[T1]{fontenc}
\usepackage{microtype}
\usepackage{amsmath,amssymb,amsfonts,amsthm}

\usepackage{newtxtext,newtxmath}
\usepackage{mathtools}
\usepackage{booktabs}
\usepackage{multirow}
\usepackage{array}
\usepackage{colortbl}
\usepackage{graphicx}
\usepackage{xcolor}
\usepackage{pifont}
\usepackage{enumitem}
\usepackage[most]{tcolorbox}
\usepackage{tikz}
\usetikzlibrary{arrows.meta,positioning,shapes.geometric,calc,fit,backgrounds}
\usepackage{pgfplots}
\pgfplotsset{compat=1.18}
\usepackage[colorlinks=true,linkcolor=blue!55!black,citecolor=blue!55!black,urlcolor=blue!55!black]{hyperref}

\newtheorem{proposition}{Proposition}

\definecolor{cOurs}{HTML}{266C7D}     %
\definecolor{cTeal}{HTML}{2A9D8F}     %
\definecolor{cClosed}{HTML}{B8574A}   %
\definecolor{cOpen}{HTML}{DDA15E}     %
\definecolor{cGemini}{HTML}{A8588F}   %
\definecolor{cBase}{HTML}{4D4D4D}     %
\definecolor{cBg}{HTML}{F6F8FB}       %
\definecolor{cRow}{HTML}{EAF3FA}      %

\newcommand{\up}{$\uparrow$}
\newcommand{\down}{$\downarrow$}

\icmltitle{Hearing Notes, Missing Melodies:\\
Why Frontier Audio Models Need Relational Pitch Geometry}

\icmltitlerunning{Hearing Notes, Missing Melodies: Why Frontier Audio Models Need Relational Pitch Geometry}

\begin{document}

\icmlteaser{%
  \newcommand{\tzb}[6]{%
  \pgfmathsetmacro{\yy}{#1 - 0.40 - 0.31*#2}%
  \pgfmathsetmacro{\xe}{\xa + \barW*#3/100}%
  \pgfmathsetmacro{\rr}{min(0.06, \barW*#3/200)}%
  \fill[#4] (\xa,\yy-\bh) -- (\xe-\rr,\yy-\bh) arc[start angle=-90, end angle=0, radius=\rr]
            -- (\xe,\yy+\bh-\rr) arc[start angle=0, end angle=90, radius=\rr] -- (\xa,\yy+\bh) -- cycle;%
  \begin{pgfonlayer}{labels}\node[anchor=west, inner sep=0.8pt, fill=white, text=black!88] at (\xe+0.08,\yy) {#5};\end{pgfonlayer}%
  \node[anchor=east, inner sep=0pt, text=black!85] at (\xa-0.14,\yy) {#6};%
}
\newcommand{\tzhead}[5]{%
  \node[anchor=base west, inner sep=0pt, font=\footnotesize, text=black!60] at (\xl,#1) {\textbf{\textcolor{black!90}{#2}}\quad #3};
  \pgfmathsetmacro{\yend}{#1 - 0.40 - 0.31*(#5-1) - 0.062 - 0.17}%
  \draw[black!55, line width=0.45pt] (\xa,#1-0.22) -- (\xa,\yend);
  \pgfmathsetmacro{\xch}{\xa + \barW*#4/100}\fill[black!15] (\xa,#1-0.22) rectangle (\xch,\yend);
}
\newcommand{\tzchance}[3]{%
  \pgfmathsetmacro{\yend}{#1 - 0.40 - 0.31*(#3-1) - 0.062 - 0.17}%
  \pgfmathsetmacro{\xch}{\xa + \barW*#2/100}\draw[black!78, line width=0.75pt, dash pattern=on 2.2pt off 1.3pt] (\xch,#1-0.22) -- (\xch,\yend);
}
\newcommand{\tzours}[3]{\tzb{#1}{#2}{#3}{cOurs}{\normalsize\bfseries #3}{\footnotesize\bfseries + Pitch-RoPE (ours)}}
\newcommand{\tzred}[4]{\tzb{#1}{#2}{#3}{cClosed}{\footnotesize #3}{\footnotesize #4}}
\newcommand{\tzlight}[4]{\tzb{#1}{#2}{#3}{cOurs!44}{\footnotesize #3}{\footnotesize #4}}
\newcommand{\tzbase}[4]{\tzb{#1}{#2}{#3}{cOurs!24}{\footnotesize #3}{\footnotesize #4}}
\newcommand{\tzv}[4]{%
  \pgfmathsetmacro{\yt}{\yb + \ys*#2}%
  \ifdim #2pt>0pt
  \fill[#3] (#1-0.26,\yb) -- (#1-0.26,\yt-0.05) arc[start angle=180, end angle=90, radius=0.05]
            -- (#1+0.21,\yt) arc[start angle=90, end angle=0, radius=0.05] -- (#1+0.26,\yb) -- cycle;\fi
  \node[anchor=south, inner sep=1.8pt, font=\small\bfseries, text=black!90] at (#1,\yt) {#2};
  \node[anchor=north, align=center, inner sep=1.6pt, font=\scriptsize, text=black!72] at (#1,\yb-0.03) {#4};
}
\pgfdeclarelayer{background}\pgfdeclarelayer{labels}\pgfsetlayers{background,main,labels}%
\begin{tikzpicture}[x=1cm, y=1cm]
  \useasboundingbox (0,0.62) rectangle (17.1,8.70);
  \def\bh{0.115}

  \draw[black!32, line width=0.4pt] (0,8.60) -- (6.55,8.60);
  \node[anchor=west, inner sep=0pt, font=\footnotesize\bfseries, text=cOurs!92!black] at (0,8.37) {Frontier models hear the notes, not the distance};
  \def\yb{3.85}\def\ys{0.0395}
  \draw[black!55, line width=0.45pt] (0.05,\yb) -- (6.45,\yb);
  \tzv{0.40}{85.0}{cClosed!36}{which is\\[-1pt]higher}
  \tzv{1.14}{30.0}{cClosed}{1--4}
  \tzv{1.76}{15.4}{cClosed}{5--7}
  \tzv{2.38}{0.0}{cClosed}{8--12}
  \draw[black!45, line width=0.45pt] (0.86,\yb-0.52) -- (0.86,\yb-0.58) -- (2.66,\yb-0.58) -- (2.66,\yb-0.52);
  \node[anchor=north, inner sep=1.5pt, font=\scriptsize\bfseries, text=black!88] at (1.76,\yb-0.58) {how far apart (semitones)};
  \node[anchor=north, inner sep=0pt, font=\footnotesize\bfseries, text=black!92] at (1.40,\yb-1.02) {GPT-6.3 Astra};
  \tzv{3.32}{91.6}{cClosed!36}{which\\[-1pt]note}
  \tzv{4.16}{15.6}{cClosed}{melody\\[-1pt]shape}
  \tzv{4.96}{15.7}{cClosed}{interval}
  \tzv{5.76}{9.1}{cClosed}{two at\\[-1pt]once}
  \draw[black!45, line width=0.45pt] (3.84,\yb-0.52) -- (3.84,\yb-0.58) -- (6.08,\yb-0.58) -- (6.08,\yb-0.52);
  \node[anchor=north, inner sep=1.5pt, font=\scriptsize\bfseries, text=black!88] at (4.96,\yb-0.58) {relations};
  \node[anchor=north, inner sep=0pt, font=\footnotesize\bfseries, text=black!92] at (4.70,\yb-1.02) {Qwen-3.5 Omni Plus$^{\dagger}$};
  \def\kx{0.15}\def\kb{0.80}\def\kw{0.26}
  \draw[black!14, line width=0.4pt] (0.05,2.34) -- (6.45,2.34);
  \node[anchor=west, inner sep=0pt, font=\footnotesize, text=black!88] at (\kx,2.08) {\textbf{A real test clip:} two notes, nine semitones apart};
  \foreach \i in {0,...,9} { \draw[black!50, line width=0.4pt, fill=white] (\kx+\i*\kw,\kb) rectangle (\kx+\kw+\i*\kw,\kb+0.92); }
  \foreach \i in {0,2,3,5,6,7} { \fill[black!80] (\kx+\kw+\i*\kw-0.08,\kb+0.38) rectangle (\kx+\kw+\i*\kw+0.08,\kb+0.92); }
  \foreach \i in {2,7} { \fill[black!82] (\kx+\kw/2+\i*\kw,\kb+0.18) circle (0.07); }
  \draw[cOurs, line width=1.1pt] (\kx+\kw/2+7*\kw,\kb+0.18) circle (0.12);
  \draw[cClosed, line width=1.1pt] (\kx+\kw/2+6*\kw,\kb+0.18) circle (0.12);
  \node[anchor=west, inner sep=0pt, font=\footnotesize, text=black!88] at (3.10,1.52) {\textbf{GPT-6.3 Astra} answers 7\,\textcolor{cClosed}{\ding{55}}};
  \node[anchor=west, inner sep=0pt, font=\footnotesize\bfseries, text=black!92] at (3.10,1.10) {+ Pitch-RoPE answers 9\,\textcolor{cOurs}{\ding{51}}};
  \draw[black!14, line width=0.5pt] (6.75,0.72) -- (6.75,8.60);

  \def\xl{7.00}\def\xa{9.62}\def\barW{6.95}
  \draw[black!32, line width=0.4pt] (\xl,8.60) -- (17.1,8.60);
  \node[anchor=west, inner sep=0pt, font=\footnotesize\bfseries, text=cOurs!92!black] (hdr) at (\xl,8.37) {Official PitchBench: exact answers, \%};
  \node[anchor=west, inner sep=0pt, font=\footnotesize, text=black!60] at ([xshift=0.45cm]hdr.east)
    {\tikz[baseline=-0.6ex]{\fill[black!15] (0,-0.13) rectangle (0.30,0.13);\draw[black!78, line width=0.75pt, dash pattern=on 2.2pt off 1.3pt] (0.30,-0.16) -- (0.30,0.16);}\;the score of random guessing};

  \def\y{7.93}
  \tzhead{\y}{How far apart?}{two notes in a row}{4}{6}
  \tzred{\y}{0}{13.3}{\textbf{GPT-6.3 Astra}}
  \tzred{\y}{1}{19.5}{Gemini 3.1 Pro$^{\dagger}$}
  \tzred{\y}{2}{15.7}{Qwen-3.5 Omni Plus$^{\dagger}$}
  \tzbase{\y}{3}{7.6}{Qwen2.5-Omni-7B}
  \tzlight{\y}{4}{46.3}{+ SFT}
  \tzours{\y}{5.2}{93.6}
  \tzchance{\y}{4}{6}

  \def\y{5.41}
  \tzhead{\y}{How far apart?}{two notes at once}{8.3}{6}
  \tzred{\y}{0}{11.7}{\textbf{GPT-6.3 Astra}}
  \tzred{\y}{1}{6.9}{Gemini 3.1 Pro$^{\dagger}$}
  \tzred{\y}{2}{9.1}{Qwen-3.5 Omni Plus$^{\dagger}$}
  \tzbase{\y}{3}{5.6}{Qwen2.5-Omni-7B}
  \tzlight{\y}{4}{24.5}{+ SFT}
  \tzours{\y}{5.2}{58.9}
  \tzchance{\y}{8.3}{6}

  \def\y{2.89}
  \tzhead{\y}{Which kind of chord?}{ten kinds}{10}{6}
  \tzred{\y}{0}{10.0}{\textbf{GPT-6.3 Astra}}
  \tzred{\y}{1}{13.0}{Gemini 3.1 Pro$^{\dagger}$}
  \tzred{\y}{2}{13.0}{Qwen-3.5 Omni Plus$^{\dagger}$}
  \tzbase{\y}{3}{10.4}{Qwen2.5-Omni-7B}
  \tzlight{\y}{4}{12.9}{+ SFT}
  \tzours{\y}{5.2}{57.8}
  \tzchance{\y}{10}{6}
\end{tikzpicture}
  
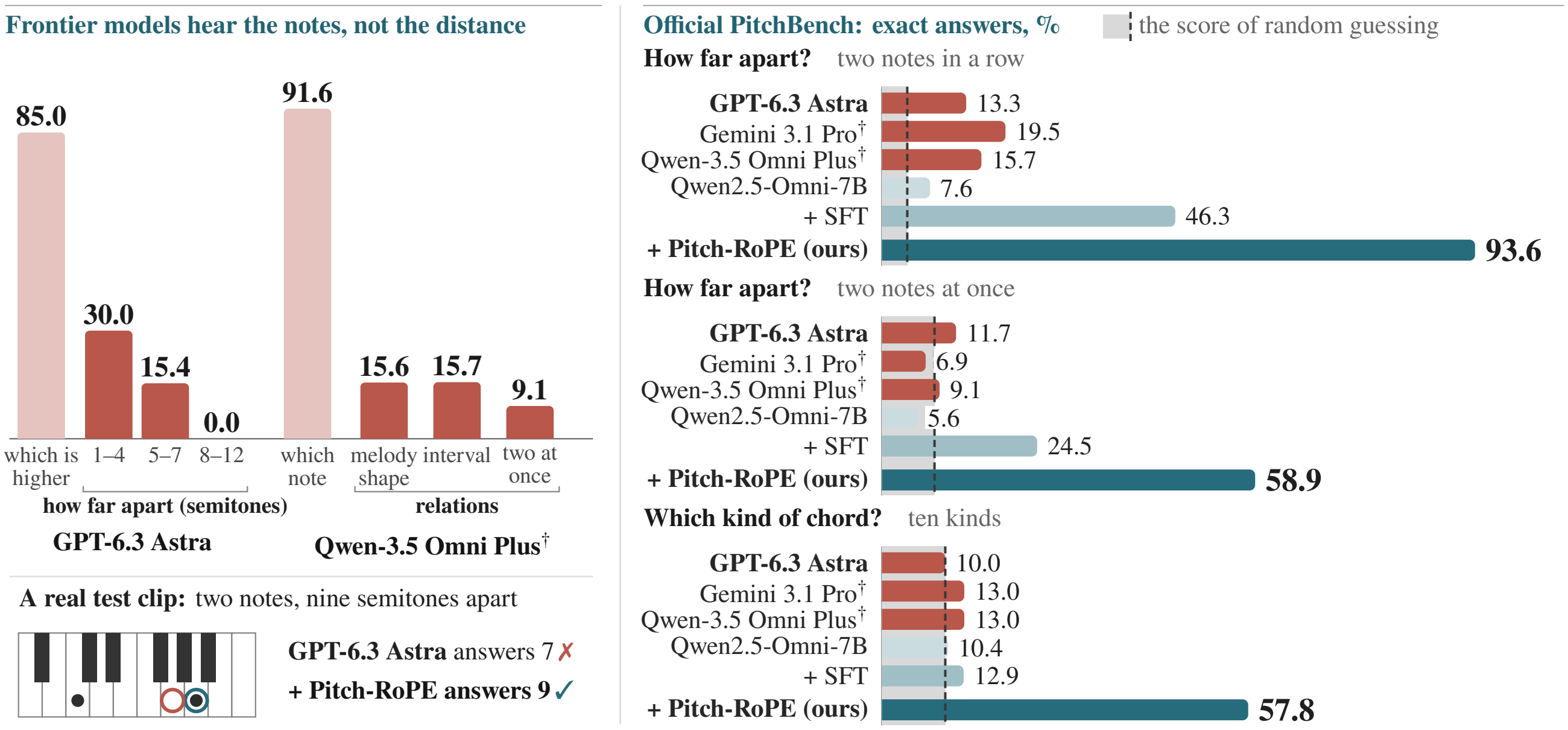
\captionof{figure}{\textbf{Frontier audio models hear the notes, not the distance between them.} \emph{Left:} GPT-6.3 Astra tells which of two notes is higher, but rarely how far apart they are; Qwen-3.5 Omni Plus names a single note, but not the relations between notes. \emph{Right:} official PitchBench \citep{pitchbench2026}; SFT and Pitch-RoPE share data, steps and adapter, and differ only in the side stream (means of three seeds). $^{\dagger}$Published by the benchmark's authors; GPT-6.3 Astra: 60 balanced official clips per task, no tools (Table~\ref{tab:frontier_pb}).}%
  \label{fig:teaser}}
\makeicmltitle{%
  {\normalsize\bfseries Haochen Luo$^{*}$ \qquad Qi Liu}\\[3pt]
  {\small The University of Hong Kong \qquad $^{*}$Correspondence: \texttt{haochen.luo@outlook.com}}\\[2pt]
  {\small Project page: \href{https://haochen-luo.github.io/pitch-rope/}{haochen-luo.github.io/pitch-rope} \qquad Code: \href{https://github.com/Haochen-Luo/pitch-rope}{github.com/Haochen-Luo/pitch-rope}}
}

\begin{abstract}
Audio language models can now name single musical notes and tell which of two notes is higher. Yet their relative pitch, the intervals and chords that make up melody and harmony, lags far behind. We argue that the bottleneck is structural: audio tokens do not expose the translation symmetry of log-frequency pitch. We introduce \textbf{Pitch-RoPE}, a lightweight side stream that brings rotary position embeddings (RoPE) to pitch. It rotates attention by log-frequency, making intervals invariant to transposition. A third-order chroma bispectrum separates chords that share the same pairwise intervals, such as major and minor. A gate reading only the question learns by itself whether a question needs relative pitch, absolute pitch or neither, without routing labels and even for unseen phrasings. Trained on about 49k pitch items from four synthetic waveforms, Pitch-RoPE on Qwen2.5-Omni-7B raises the official PitchBench relative-pitch score from $36.3\%$ for same-data fine-tuning to $\mathbf{51.9\%}$ and harmony from $23.2\%$ to $\mathbf{53.5\%}$, leads GPT-6.3 Astra by 47 to 79 points on intervals and chords, and reaches $\mathbf{82.9\%}$ and $\mathbf{83.1\%}$ on real guitar melodies and chords from MusicListenBench and $\mathbf{86.0\%}$ on 34 real instruments never seen in training, while preserving speech and general audio. Ablations confirm that the gain comes from the geometry itself, and the recipe transfers unchanged to other audio language models, as shown on Audio Flamingo 3 and Gemma 4. Code: \url{https://github.com/Haochen-Luo/pitch-rope}
\end{abstract}

\section{Introduction}
\label{sec:intro}

\textbf{A melody is a sequence of intervals.} Sing a familiar song in any key and listeners still recognize it at once. A melody is defined not by its notes but by the intervals between them: a starting pitch, then a sequence of relative moves up and down. Transposition changes every note and none of the intervals, and listeners readily hear a transposed tune as the same melody \citep{dowling1978scale}. Harmony works the same way: a chord's quality is the pattern of intervals among its notes. Understanding music, and above all a long melody, therefore means hearing the relations between pitches.

End-to-end omni-modal foundation models now listen through \emph{native audio tokenization}: sound is turned into tokens that the language model reads directly \citep{xu2025qwen25omni,goel2025af3,gemma4_2026,openai2026astra}. They handle conversational prosody and environmental sound well, but evaluating frontier open and closed systems shows that they lack this relational hearing: they hear single pitches, not the relations between them, and the longer the melody, the less of it they follow (Figure~\ref{fig:teaser}).

\textbf{Frontier audio models hear the notes, but not the distance between them.} Native audio tokens already carry pitch height: linear probes decode pitch from frozen audio encoders \citep{sonicbench2026}, Qwen-3.5 Omni Plus names an isolated note $91.6\%$ of the time (A1) \citep{pitchbench2026}, and GPT-6.3 Astra \citep{openai2026astra} tells which of two notes is higher $85.0\%$ of the time in our zero-tool evaluation. Ask the same models \emph{how far apart} two notes are, and they collapse. On official PitchBench, every frontier model we compare stays between $6.9\%$ and $19.5\%$ on the interval between two notes in a row (D6), the interval between two notes sounding together (C2), and the quality of a chord (C3) (Table~\ref{tab:frontier_pb}). GPT-6.3 Astra names a melodic interval $13.3\%$ of the time and \emph{never} once a leap of eight semitones or more (Figure~\ref{fig:teaser}, left); its chord-quality accuracy sits at the $10\%$ chance level, with not a single major triad recognized; and its sense of melodic contour drops from $80.0\%$ to $33.3\%$ as a melody grows from three notes to eight.

\textbf{The failure is structural: not scale, not data, not the front end.} These systems are trained at a scale far beyond any academic model, yet the openly released Qwen2.5-Omni-7B fails in exactly the same way ($18.3\%$ on the 12 relative pitch and harmony tasks). Fine-tuning it for 8,500 steps on our own interval and chord tasks lifts it only to $36.3\%$; handing it, on top, an explicit pitch front end with the same side network adds nothing ($37.6\%$). Adding the relational geometry alone takes it to $\mathbf{51.9\%}$. On the three tasks above, the result is a reversal rather than an increment: \textbf{92.2\%}, \textbf{58.3\%} and \textbf{56.7\%} where GPT-6.3 Astra scores $13.3\%$, $11.7\%$ and $10.0\%$ on the very same clips, after task training on about 49k synthetic items.

\textbf{The bottleneck is broken algebraic symmetry, not missing music data.} Whereas language models long ago replaced absolute positional embeddings with relative rotary geometry (RoPE; \citealp{su2024roformer}), multimodal audio encoders remain anchored to absolute spectral coordinates. Acoustic transposition scales frequencies multiplicatively ($f \mapsto \alpha f$), acting as exact additive translation $\phi \mapsto \phi + \log_2 \alpha$ on the log-frequency group $(\mathbb{R}, +)$. Standard Mel filterbanks ($\text{Mel}(f) = 2595 \log_{10}(1 + f / 700)$, quasi-linear below $1\text{ kHz}$ across MIDI 21--83) and multichannel convolutions entangle fundamental pitch shift with fixed vocal-tract formants, mapping an identical $+5$-semitone interval in bass versus treble registers into non-isomorphic subspaces of $\mathbb{R}^{d_{\text{llm}}}$. Without group equivariance, SFT memorizes seen $(\text{register} \times \text{timbre} \times \text{tuning})$ cells and fails under unseen octaves, detuning ($A_4 \neq 440\text{ Hz}$), or real instruments.

Giving general-purpose Audio-LLMs relational pitch hearing requires solving \textbf{three coupled challenges}:
\begin{itemize}[leftmargin=1.15em, itemsep=1pt, topsep=1.5pt]
  \item \textbf{Same relations at a different height; major versus minor.} Listeners perceive a transposed melody as the \emph{same} relational structure at a \emph{different} height, while Major (0,4,7) and Minor (0,3,7) share identical pairwise semitone intervals $\{3,4,7\}$, blinding all second-order autocorrelation and power spectra.
  \item \textbf{Two shortcuts.} Trained on clean synthetic clips, the language model can read pitch straight from its own audio tokens $\mathbf{e}_t^{\text{base}}$ or subtract absolute heights, bypassing the relational stream; both shortcuts work in training and fail on real recordings and detuned audio.
  \item \textbf{One clip, different questions.} Adding the stream everywhere disturbs speech and timbre, yet a gate that reads the audio tokens can separate synthetic from real audio instead of pitch from timbre, and cannot serve both a pitch question ($g \approx 1$) and a timbre question ($g \approx 0$) on the same musical clip.
\end{itemize}

\begin{figure*}[t]
\centering
\input{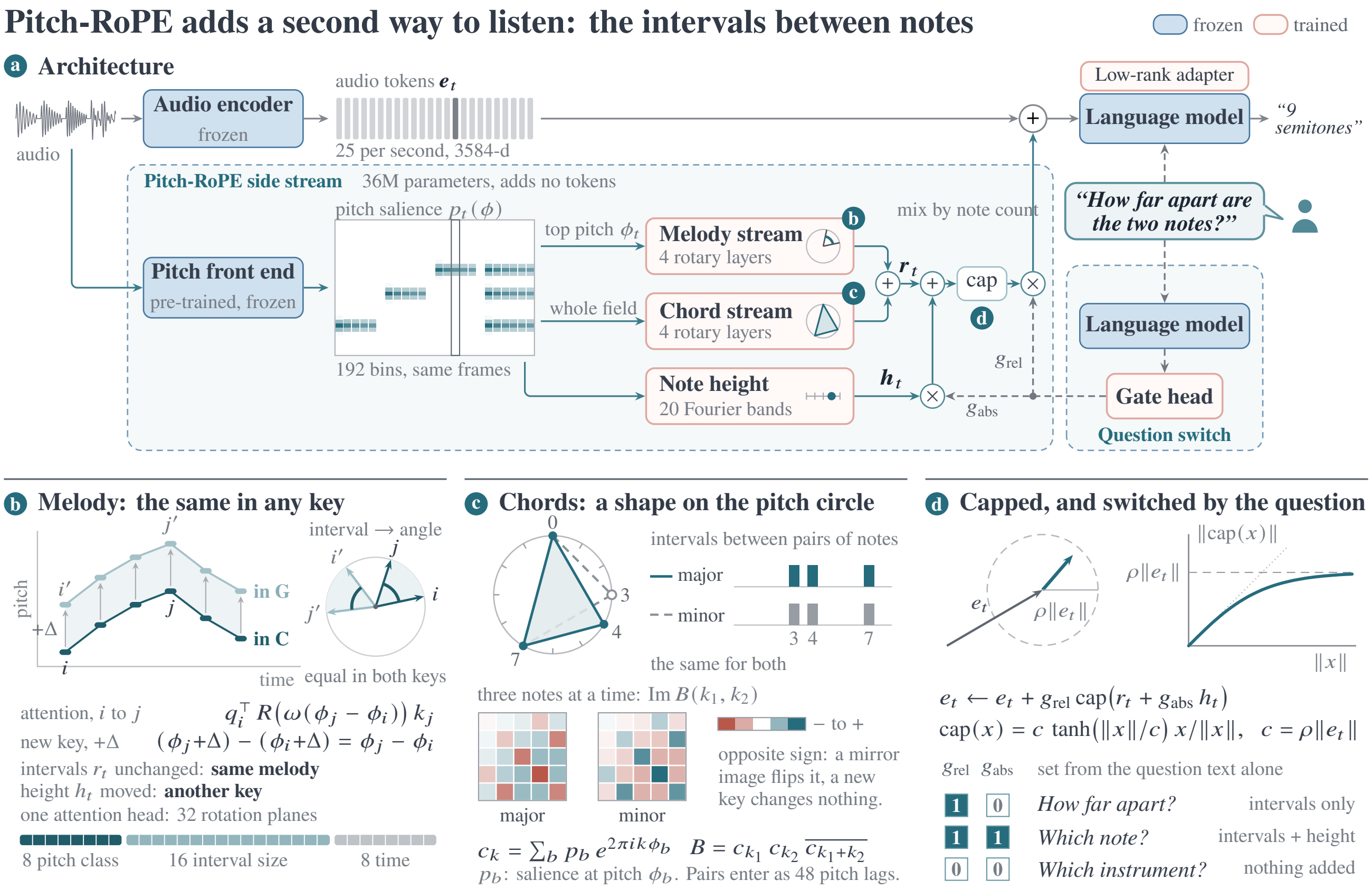}
\caption{\textbf{Pitch-RoPE adds a second way to listen.} \textbf{(a)}~Blue blocks are frozen and red blocks are trained: the audio encoder and the language model stay frozen, apart from a low-rank adapter. A pitch front end turns the waveform into a pitch-salience map, frame for frame with the audio tokens. Two stacks of rotary attention read it, one along the strongest pitch (melody) and one over the whole field (chords), and a height channel keeps where the notes lie. Their sum is added to the audio tokens the model already has, under a norm cap and a switch. The switch reads only the question text: the frozen language model encodes the question and a small gate head sets the two gates. \textbf{(b)}~Each note rotates queries, keys and values by its log-frequency, so attention sees only the differences between notes. The same melody in C and in G: every note moves by the same $\Delta$, so the interval between any two notes $i$ and $j$ does not move, and the two keys receive the same code, while the height channel still tells them apart. \textbf{(c)}~A major and a minor triad contain the same intervals between pairs of notes. A third-order product of the salience spectrum has opposite sign for the two and does not change with the key. \textbf{(d)}~The update is bounded by a fraction $\rho$ of each token's norm, and the question decides which parts pass.}
\label{fig:arch}
\end{figure*}

We address all three with \textbf{Pitch-RoPE} (Figure~\ref{fig:arch}), a lightweight equivariant pitch side stream trained \emph{solely on four synthetic oscillators in MIDI 43--79} plus speech/sound self-distillation replay (\emph{no real musical recording in task training}, \emph{zero extra context tokens}).

\noindent\textbf{Key results.} On Qwen2.5-Omni-7B (three seeds) and two further backbones:
\begin{itemize}[leftmargin=1.15em, itemsep=1pt, topsep=1.5pt]
  \item \textbf{The strongest relative pitch and harmony among the audio language models we compare.} On official PitchBench, Pitch-RoPE raises the 12 relative-pitch tasks from $36.3\%$ for same-data SFT to \textbf{51.9\%} and the 4 harmony tasks from $23.2\%$ to \textbf{53.5\%}, above every frontier model in the comparison, and leads GPT-6.3 Astra by \textbf{47 to 79 points} on intervals and chords on the same clips.
  \item \textbf{From four synthetic waveforms to real instruments.} With no music recording in task training, it reaches \textbf{82.9\%} and \textbf{83.1\%} on real guitar melodies and chords, where same-data SFT reaches about $57\%$ and GPT-6.3 Astra $70.0\%$ and $72.7\%$; \textbf{86.0\%} against $54.5\%$ on 34 instruments absent from all of our training; and \textbf{87.0\%} against $44.0\%$ in an unseen low register.
  \item \textbf{The gain comes from the geometry, and the switch keeps everything else.} With the same front end, layers, data and training steps, removing only the rotations and the bispectrum takes the 34 unseen instruments from $85.5\%$ to $57.2\%$. On the same real clips, the switch set by the question keeps both pitch and timbre, where either fixed setting loses one of them (Figure~\ref{fig:switch}), and nine speech and general audio benchmarks stay within sampling noise.
  \item \textbf{The same recipe works on other backbones.} Transferred to Audio Flamingo 3 and Gemma 4 without tuning any hyperparameter, it lifts melodic intervals, harmonic intervals and chord quality by \textbf{44 to 85 points} over same-data SFT.
\end{itemize}

\section{Related Work}
\label{sec:related}

\textbf{Pitch and Music Reasoning in Audio-LLMs.} Recent diagnostic suites, including PitchBench \citep{pitchbench2026}, MUSE \citep{muse2025}, SonicBench \citep{sonicbench2026}, and MusicListenBench \citep{roy2026musiclistenbench}, document severe deficits in relative pitch and harmony perception across open and proprietary Audio-LLMs. \citet{roy2026musiclistenbench} show that even GRPO reinforcement learning leaves models fragile to sound-only perturbations such as background hiss and room echo, and that no training run they tried teaches relative pitch. Rather than scaling labeled music corpora, we supply the missing log-frequency group geometry using four synthetic waveforms alone.

\textbf{Group-Equivariant Attention and Auditory Geometry.} Group-equivariant networks \citep{cohen2016group} and RoPE \citep{su2024roformer} enforce translation symmetries structurally, while Geometric Transform Attention (GTA; \citealp{miyato2024gta}) pairs $Q/K/V$ rotations with inverse output rotation for value-level equivariance. In standalone pitch tracking, PESTO \citep{riou2025pesto} exploits the shift equivariance of a variable-Q transform for monophonic $f_0$ estimation, echoing Shepard's helical chroma--height pitch model \citep{shepard1982geometrical}. We are not aware of prior work that embeds paired-value log-frequency rotary attention and 3rd-order polyphonic bispectral invariants directly into multimodal LLM token fusion.

\textbf{Instruction-Conditioned Multimodal Routing.} Instruction-conditioned processing has been explored in vision-language models, from instruction-aware feature extraction \citep{dai2023instructblip} to query-routed experts and encoder layers \citep{zong2024mova,mol2026}, and in audio-language models that gate audio influence by the instruction \citep{selectivelistening2026} or adapt per-query latent computation \citep{adaloop2026}. Unlike gating existing features, we identify the confound that arises when a gate on a newly added stream reads audio whose domain differs between tasks, and show that Hard-Concrete sparsification \citep{louizos2018learning} on the question text alone finds a three-state routing without routing labels.

\section{Method: Pitch-RoPE}
\label{sec:method}

Let $\mathbf{e}_{1:T}^{\text{base}} \in \mathbb{R}^{T \times d_{\text{llm}}}$ be the 25 Hz audio token sequence ($40\text{ ms}$ hop) of a frozen native Audio-LLM tower. We add a bounded continuous residual vector in-place at each frame $t \in \{1,\dots,T\}$:
\begin{equation}
\label{eq:fusion}
\mathbf{e}_t^{\text{fused}} = \mathbf{e}_t^{\text{base}} + g_{\text{rel}}(q)\,\mathcal{C}_{\rho}\!\Big(s_{\text{rms}}\big(\mathbf{o}_t^{\text{rel}} + g_{\text{abs}}(q)\,\mathbf{h}_t^{\text{abs}}\big)\Big),
\end{equation}
where $\mathbf{o}_t^{\text{rel}}, \mathbf{h}_t^{\text{abs}}$ ($\mathbf{r}_t, \mathbf{h}_t$ in Figure~\ref{fig:arch}; $36\text{M}$ side-stream parameters) are the relational and height streams, $(g_{\text{rel}}(q), g_{\text{abs}}(q)) \in [0, 1]^2$ is our audio-blind question switch (\S\ref{sec:switch}), $s_{\text{rms}}$ normalizes per-dimension RMS across backbones, and $\mathcal{C}_{\rho}(\mathbf{x}) = \mathbf{x} \cdot \frac{c \tanh(\|\mathbf{x}\|_2 / c)}{\|\mathbf{x}\|_2}$ with $c = \rho \|\mathbf{e}_t^{\text{base}}\|_2$ bounds residual norms relative to each audio token while masking unvoiced frames (Figure~\ref{fig:arch}d).

\subsection{Melody: Rotating by Log-Frequency}
\label{sec:pitch_rope}

Acoustic transposition scales frequencies by $\alpha > 0$ ($f(t) \mapsto \alpha f(t)$), which becomes exact additive translation $\phi_t \mapsto \phi_t + \Delta$ ($\Delta = \log_2 \alpha$) in octave log-frequency coordinates $\phi_t = \log_2(f(t) / 440\text{ Hz})$, unifying 12-TET shifts ($\Delta = k/12$) and continuous microtonal detuning ($\Delta \in \mathbb{R}$).

\textbf{Pitch Front End.} A frozen $0.15\text{M}$-parameter translation-equivariant CNN maps a harmonic constant-Q transform (HCQT) to a 25 Hz pitch-salience field $\mathbf{S} \in [0,1]^{T \times 192}$ across 8 octaves (MIDI 12--108, 24 bins/octave) and voicing confidence $v_t \in [0,1]$. This front end trains \emph{only} on isolated single notes from non-vocal NSynth instruments \citep{engel2017nsynth} and synthetic oscillators restricted to MIDI 43--79; CQT weight sharing extrapolates peak detection across all 8 octaves. The monophonic track $(\phi_t, v_t)$ extracts the parabolically interpolated dominant peak of $\mathbf{S}_t$.

\textbf{Rests Between Notes.} Real music and speech interleave voiced segments ($v_t \ge 0.5$) with unvoiced rests ($v_t < 0.5$). Naive zeroing $\phi_t \leftarrow v_t \phi_t$ violates shift invariance because $0 - (\phi_{t_1} + \Delta) = -\phi_{t_1} - \Delta$ leaks $\Delta$. We instead linearly interpolate $\hat{\phi}_t = (1 - \lambda_t)\phi_{t_L} + \lambda_t \phi_{t_R}$ ($\lambda_t = \frac{t - t_L}{t_R - t_L} \in [0,1]$) between bounding voiced frames $(t_L, t_R)$ with endpoint clamping, feeding $v_t$ and pitch-invariant energy/flux features $\mathbf{z}_t$ as content vectors.

\textbf{Rotating Queries, Keys and Values.} Standard $Q/K$-only RoPE degenerates on sustained steady-envelope notes ($\mathbf{z}_t \equiv \mathbf{z}_0$): value vectors $\mathbf{v}_t \equiv \mathbf{v}_0$ carry zero pitch information, so $\sum_{t_2} \alpha_{t_1,t_2}\mathbf{v}_0 = \mathbf{v}_0$ erases interval magnitudes. Following GTA \citep{miyato2024gta}, we partition rotary planes into phrase-local time $\tau_t$, octave-periodic Shepard chroma harmonics ($\omega_k = 2\pi k, k=1..8$), and multi-scale interval frequencies ($\omega_j \in [\pi/4, 24\pi]$), rotating $Q, K,$ \emph{and} $V$ by $R(\tau_t, \hat{\phi}_t) \in SO(d_h)$ and left-multiplying the attention output by $R(\tau_{t_1}, \hat{\phi}_{t_1})^\top$:
\begin{equation}
\label{eq:gta}
\begin{aligned}
\mathbf{o}_{t_1} &= R(\tau_{t_1}, \hat{\phi}_{t_1})^\top \sum_{t_2=1}^{T} \alpha_{t_1, t_2} R(\tau_{t_2}, \hat{\phi}_{t_2})\mathbf{v}_{t_2} \\
&= \sum_{t_2=1}^{T} \alpha_{t_1, t_2} R\!\big(\tau_{t_2} - \tau_{t_1},\; \hat{\phi}_{t_2} - \hat{\phi}_{t_1}\big)\mathbf{v}_{t_2}.
\end{aligned}
\end{equation}

\begin{proposition}[Global Transposition \& Detuning Invariance]
\label{prop:invariance}
Under any global frequency scaling $f(t) \mapsto \alpha f(t)$ ($\alpha > 0$) on voiced frames, convex unvoiced interpolation satisfies $\tilde{\hat{\phi}}_t = \hat{\phi}_t + \log_2 \alpha$ for all $t \in \{1,\dots,T\}$, and every layer of Paired-Value Pitch-RoPE produces identical outputs $\tilde{\mathbf{o}}_t \equiv \mathbf{o}_t$.
\end{proposition}
\begin{proof}
Convexity yields $(1-\lambda_t)(\phi_{t_L}+\Delta) + \lambda_t(\phi_{t_R}+\Delta) = \hat{\phi}_t + \Delta$ ($\Delta = \log_2 \alpha$), so $\tilde{\hat{\phi}}_{t_2} - \tilde{\hat{\phi}}_{t_1} = \hat{\phi}_{t_2} - \hat{\phi}_{t_1}$ for all pairs $(t_1, t_2)$. Since planar rotations satisfy $R(a)^\top R(b) = R(b-a)$ and $\mathbf{z}_t, v_t$ are shift-invariant, both $\alpha_{t_1,t_2}$ and value summands in Eq.~\eqref{eq:gta} remain invariant across layers (verified numerically to $<10^{-6}$ relative error).
\end{proof}

To compare phrases across long silences ($6\text{--}9\text{ s}$), rests $\ge 0.28\text{ s}$ reset phrase-local time $\tau_t$ and add a learned $3$-state phrase-order bias (same, earlier or later phrase).

\subsection{Chords: A Third-Order Invariant}
\label{sec:bispectrum}

On polyphonic frames, let $p_{t,b} = \tilde{s}_{t,b} / \sum_{b'} \tilde{s}_{t,b'}$ ($\tilde{s}_{t,b} = \max(0, S_{t,b} - 0.05)$) be the normalized pitch distribution over bin coordinates $\phi_b$. Across time, queries and keys rotate by the empirical characteristic function $c_t(\omega) = \sum_b p_{t,b} e^{i \omega \phi_b}$, whose inner product $\operatorname{Re}[c_{t_1}(\omega) c_{t_2}(\omega)^*]$ captures shift-invariant cross-chord voice-leading intervals. Within a single chord, however, second-order invariants hit an exact algebraic barrier (Figure~\ref{fig:arch}c):

\begin{proposition}[Mirror-Chord Degeneracy \& Bispectral Completeness]
\label{prop:bispectrum}
Let $p$ and $\bar{p}$ be pitch-reflected chords ($\bar{p}(\phi) = p(-\phi + c)$, e.g., Major (0,4,7) vs.\ Minor (0,3,7), or Dominant 7th (0,4,7,10) vs.\ Half-Diminished 7th (0,3,6,10)). Every second-order shift invariant, including lag autocorrelation $a(d) = \sum_b p_b p_{b+d}$ and power spectrum $|c(\omega)|^2$, is identical for $p$ and $\bar{p}$. In contrast, the 3rd-order Chroma Bispectrum over octave-periodic harmonics $c_k = \sum_b p_b e^{i 2\pi k \phi_b}$ ($1 \le k_1 \le k_2 \le 6$),
\begin{equation}
\label{eq:bispectrum}
B(k_1, k_2) = \frac{c_{k_1}\, c_{k_2}\, c_{k_1 + k_2}^*}{\tilde{e}_0^{3/2}}, \qquad \tilde{e}_0 = \frac{e_{0,\text{one}}}{\max(0.5, N_t)},
\end{equation}
is invariant to any transposition $\phi \mapsto \phi + \Delta$ and to moving single notes by octaves, while conjugating under reflection ($B_{\bar{p}}(k_1,k_2) = B_p(k_1,k_2)^*$), reversing the sign of $\operatorname{Im} B(k_1,k_2) \neq 0$.
\end{proposition}
\begin{proof}
Reflection $\phi_b \mapsto -\phi_b + c$ maps $c_k \mapsto e^{i 2\pi k c} c_k^*$, preserving $|c(\omega)|^2$ and $a(d)$. In Eq.~\eqref{eq:bispectrum}, translation $+\Delta$ multiplies the numerator by $e^{i 2\pi (k_1 + k_2 - (k_1+k_2))\Delta} = 1$, whereas reflection cancels $e^{i 2\pi(k_1+k_2-(k_1+k_2))c} = 1$ and conjugates $c_{k_1}c_{k_2}c_{k_1+k_2}^* \mapsto (c_{k_1}c_{k_2}c_{k_1+k_2}^*)^*$, flipping $\operatorname{Im} B(1,2) \neq 0$ between mirror triads such as (0,4,7) and (0,3,7).
\end{proof}

sus2 and sus4 chords can consist of exactly the same notes (C--D--G is both Csus2 and Gsus4); the skewness of the log-frequency distribution, i.e.\ whether the notes bunch low or high, tells them apart. A harmonic-aware note-count soft router merges the monophonic and polyphonic streams ($\mathbf{o}_t^{\text{rel}} = w_t^{\text{mono}}\tanh(\gamma_m)\mathbf{o}_t^{\text{mono}} + w_t^{\text{poly}}\tanh(\gamma_p)\mathbf{o}_t^{\text{poly}}$) while discounting overtone peaks at integer harmonic multiples of low fundamentals. Parallel covariant height embeddings $\mathbf{h}_t^{\text{abs}}$ use a 20-band Fourier basis (4 sub-octave bands, 12 exact chroma harmonics $\{2\pi k\}_{k=1}^{12}$, and 4 fine cent bands) plus a polyphonic height head to support note naming and register comparison.

\subsection{Shortcut Suppression}
\label{sec:shortcuts}

Standard cross-entropy on clean synthetic clips permits two shortcuts: reading pitch directly from the model's own audio tokens $\mathbf{e}_t^{\text{base}}$ (clean on synthetic oscillators, unreliable on real instruments) or subtracting absolute height $\mathbf{h}_t^{\text{abs}}$ (collapsing outside training octaves or under detuning). We suppress both during training:
\begin{enumerate}[leftmargin=1.35em, itemsep=1.5pt, topsep=2pt]
    \item \textbf{Audio-token masking}: On relational items, a second pass replaces each of the backbone's own audio tokens by the corpus-mean direction $\bar{\mathbf{u}}$ while keeping its norm ($\tilde{\mathbf{e}}_t^{\text{base}} = \|\mathbf{e}_t^{\text{base}}\|_2 \bar{\mathbf{u}}$) and zeros $\mathbf{h}_t^{\text{abs}}$, optimizing $\mathcal{L}_{\text{mask}} = \text{CE}(p_\theta(\cdot|\tilde{\mathbf{e}}), y) + \text{KL}(\text{sg}[p_\theta(\cdot|\tilde{\mathbf{e}})] \,\|\, p_\theta(\cdot|\mathbf{e}^{\text{fused}}))$.
    \item \textbf{Height randomization}: On intact-branch relational items, $\mathbf{h}_t^{\text{abs}}$ receives independent random pitch heights, enforcing $I(\mathbf{h}^{\text{abs}}; y \mid \text{task} \in \mathcal{T}_{\text{rel}}) = 0$ ($<0.5\%$ accuracy difference when muting height at inference).
\end{enumerate}
Table~\ref{tab:items} lists every kind of training item.

\begin{table}[t]
\centering
\caption{\textbf{What the model is trained on.} Rows are the kinds of training item; the middle columns are the three inputs of the language model, and \textcolor{black!45}{\ding{51}} means the input is left as it is. Masking leaves the intervals as the only source of pitch; random height leaves them as the only source of a relation. On speech and sound the target is the answer the model gave before training.}
\label{tab:items}
\small
\setlength{\tabcolsep}{3.6pt}
\begin{tabular}{@{}lcccl@{}}
\toprule
& \multicolumn{3}{c}{\textbf{Input to the language model}} & \\
\cmidrule(lr){2-4}
\textbf{Training item} & \textbf{Audio} & \textbf{Intervals} & \textbf{Height} & \textbf{Target} \\
\midrule
Pitch questions & \textcolor{black!45}{\ding{51}} & \textcolor{black!45}{\ding{51}} & \textcolor{black!45}{\ding{51}} & correct \\
Audio-token masking & \textbf{masked} & \textcolor{black!45}{\ding{51}} & \textbf{off} & correct \\
Height randomization & \textcolor{black!45}{\ding{51}} & \textcolor{black!45}{\ding{51}} & \textbf{random} & correct \\
Speech and sound & \textcolor{black!45}{\ding{51}} & \textcolor{black!45}{\ding{51}} & \textcolor{black!45}{\ding{51}} & \textbf{original} \\
\bottomrule
\end{tabular}
\end{table}

\subsection{A Question Switch That Reads Only the Question}
\label{sec:switch}

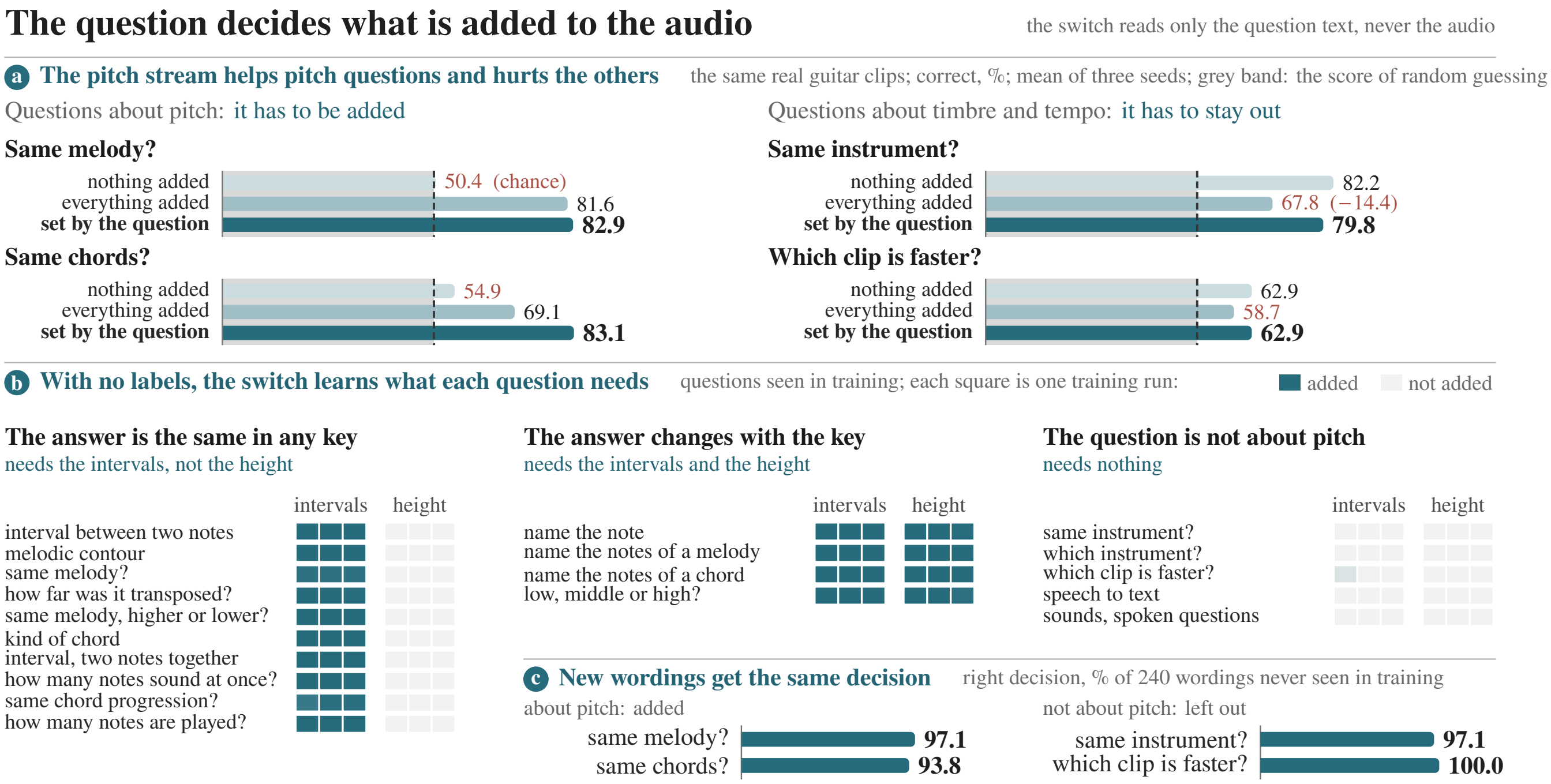
\begin{figure*}[t]
\centering
\colorlet{cellbg}{black!5}
\pgfdeclarelayer{background}\pgfdeclarelayer{labels}\pgfsetlayers{background,main,labels}%
\begin{tikzpicture}[x=1cm, y=1cm]
  \useasboundingbox (0,-0.10) rectangle (17.1,9.02);
  \def\bh{0.082}
  \newcommand{\swtag}[2]{\node[circle, fill=cOurs, inner sep=0pt, minimum size=0.29cm, font=\scriptsize\bfseries, text=white] at (#1) {#2};}
  \newcommand{\swbar}[5]{%
    \pgfmathsetmacro{\xe}{\xa + \barW*#2/100}%
    \fill[#3] (\xa,#1-\bh) -- (\xe-0.05,#1-\bh) arc[start angle=-90, end angle=0, radius=0.05]
              -- (\xe,#1+\bh-0.05) arc[start angle=0, end angle=90, radius=0.05] -- (\xa,#1+\bh) -- cycle;
    \begin{pgfonlayer}{labels}\node[anchor=west, inner sep=0.8pt, fill=white, text=black!88] at (\xe+0.07,#1) {#4};\end{pgfonlayer}%
    \node[anchor=east, inner sep=0pt, text=black!85] at (\xa-0.14,#1) {#5};%
  }
  \newcommand{\swq}[8]{%
    \node[anchor=base west, inner sep=0pt, font=\footnotesize\bfseries, text=black!90] at (\xl,#1) {#2};
    \fill[black!15] (\xa,#1-0.16) rectangle ({\xa+\barW*0.5},#1-0.92);
    \swbar{#1-0.30}{#6}{cOurs!24}{#3}{\scriptsize nothing added}
    \swbar{#1-0.54}{#7}{cOurs!44}{#4}{\scriptsize everything added}
    \swbar{#1-0.78}{#8}{cOurs}{#5}{\scriptsize\bfseries set by the question}
    \draw[black!55, line width=0.45pt] (\xa,#1-0.16) -- (\xa,#1-0.92);
    \draw[black!78, line width=0.75pt, dash pattern=on 2.2pt off 1.3pt] ({\xa+\barW*0.5},#1-0.16) -- ({\xa+\barW*0.5},#1-0.92);
  }
  \newcommand{\swblock}[2]{%
    \node[anchor=base west, inner sep=0pt, font=\footnotesize\bfseries, text=black!90] at (\bx,3.98) {#1};
    \node[anchor=base west, inner sep=0pt, font=\scriptsize, text=cOurs!92!black] at (\bx,3.68) {#2};
    \node[anchor=base, inner sep=0pt, font=\scriptsize, text=black!70] at (\bx+3.745,3.21) {intervals};
    \node[anchor=base, inner sep=0pt, font=\scriptsize, text=black!70] at (\bx+4.765,3.21) {height};
  }
  \newcommand{\swrow}[4]{%
    \pgfmathsetmacro{\ry}{2.88 - 0.245*#1}%
    \node[anchor=west, inner sep=0pt, font=\scriptsize, text=black!85] at (\bx,\ry+0.102) {#2};
    \foreach \v [count=\c from 0] in {#3} { \fill[cOurs!\v!cellbg] (\bx+3.34+\c*0.27,\ry) rectangle ++(0.27,0.205); \draw[white, line width=0.6pt] (\bx+3.34+\c*0.27,\ry) rectangle ++(0.27,0.205); }
    \foreach \v [count=\c from 0] in {#4} { \fill[cOurs!\v!cellbg] (\bx+4.36+\c*0.27,\ry) rectangle ++(0.27,0.205); \draw[white, line width=0.6pt] (\bx+4.36+\c*0.27,\ry) rectangle ++(0.27,0.205); }
  }

  \node[anchor=west, inner sep=0pt, font=\bfseries\large, text=black!88] at (0,8.78) {The question decides what is added to the audio};
  \node[anchor=east, inner sep=0pt, font=\scriptsize, text=black!58] at (17.1,8.76) {the switch reads only the question text, never the audio};

  \draw[black!32, line width=0.4pt] (0,8.42) -- (17.1,8.42);
  \swtag{0.145,8.19}{a}
  \node[anchor=west, inner sep=0pt, font=\footnotesize\bfseries, text=cOurs!92!black] (ha) at (0.40,8.19) {The pitch stream helps pitch questions and hurts the others};
  \node[anchor=west, inner sep=0pt, font=\scriptsize, text=black!58] at ([xshift=0.35cm]ha.east) {the same real guitar clips; correct, \%; mean of three seeds; grey band: the score of random guessing};
  \def\barW{4.85}
  \def\xl{0}\def\xa{2.50}
  \node[anchor=base west, inner sep=0pt, font=\footnotesize, text=black!60] at (\xl,7.72) {Questions about pitch: \textcolor{cOurs!92!black}{it has to be added}};
  \swq{7.28}{Same melody?}{\scriptsize\textcolor{cClosed!92!black}{50.4\enspace(chance)}}{\scriptsize 81.6}{\footnotesize\bfseries 82.9}{50.4}{81.6}{82.9}
  \swq{6.04}{Same chords?}{\scriptsize\textcolor{cClosed!92!black}{54.9}}{\scriptsize 69.1}{\footnotesize\bfseries 83.1}{54.9}{69.1}{83.1}
  \def\xl{8.75}\def\xa{11.25}
  \node[anchor=base west, inner sep=0pt, font=\footnotesize, text=black!60] at (\xl,7.72) {Questions about timbre and tempo: \textcolor{cOurs!92!black}{it has to stay out}};
  \swq{7.28}{Same instrument?}{\scriptsize 82.2}{\scriptsize\textcolor{cClosed!92!black}{67.8\enspace($-$14.4)}}{\footnotesize\bfseries 79.8}{82.2}{67.8}{79.8}
  \swq{6.04}{Which clip is faster?}{\scriptsize 62.9}{\scriptsize\textcolor{cClosed!92!black}{58.7}}{\footnotesize\bfseries 62.9}{62.9}{58.7}{62.9}

  \draw[black!32, line width=0.4pt] (0,4.92) -- (17.1,4.92);
  \swtag{0.145,4.69}{b}
  \node[anchor=west, inner sep=0pt, font=\footnotesize\bfseries, text=cOurs!92!black] (hb) at (0.40,4.69) {With no labels, the switch learns what each question needs};
  \node[anchor=west, inner sep=0pt, font=\scriptsize, text=black!58] at ([xshift=0.35cm]hb.east) {questions seen in training; each square is one training run:};
  \fill[cOurs] (14.62,4.60) rectangle ++(0.24,0.18); \node[anchor=west, inner sep=2pt, font=\scriptsize, text=black!58] at (14.86,4.69) {added};
  \fill[cellbg] (15.78,4.60) rectangle ++(0.24,0.18); \node[anchor=west, inner sep=2pt, font=\scriptsize, text=black!58] at (16.02,4.69) {not added};

  \def\bx{0}
  \swblock{The answer is the same in any key}{needs the intervals, not the height}
  \swrow{0}{interval between two notes}{100,100,100}{0,0,0}
  \swrow{1}{melodic contour}{100,100,100}{0,0,0}
  \swrow{2}{same melody?}{96,96,96}{0,0,0}
  \swrow{3}{how far was it transposed?}{100,100,99}{0,0,0}
  \swrow{4}{same melody, higher or lower?}{100,100,100}{0,0,0}
  \swrow{5}{kind of chord}{100,100,100}{0,0,0}
  \swrow{6}{interval, two notes together}{100,100,100}{0,0,0}
  \swrow{7}{how many notes sound at once?}{100,100,99}{0,0,0}
  \swrow{8}{same chord progression?}{91,98,98}{0,0,0}
  \swrow{9}{how many notes are played?}{100,100,100}{0,0,0}
  \def\bx{5.95}
  \swblock{The answer changes with the key}{needs the intervals and the height}
  \swrow{0}{name the note}{100,100,100}{100,100,99}
  \swrow{1}{name the notes of a melody}{100,100,100}{100,100,100}
  \swrow{2}{name the notes of a chord}{100,100,100}{100,100,100}
  \swrow{3}{low, middle or high?}{100,100,100}{100,100,97}
  \def\bx{11.90}
  \swblock{The question is not about pitch}{needs nothing}
  \swrow{0}{same instrument?}{0,0,0}{0,0,0}
  \swrow{1}{which instrument?}{0,0,0}{0,0,0}
  \swrow{2}{which clip is faster?}{11,1,0}{0,0,0}
  \swrow{3}{speech to text}{0,0,0}{0,0,0}
  \swrow{4}{sounds, spoken questions}{0,0,0}{0,0,0}

  \draw[black!32, line width=0.4pt] (5.95,1.52) -- (17.1,1.52);
  \swtag{6.095,1.29}{c}
  \node[anchor=west, inner sep=0pt, font=\footnotesize\bfseries, text=cOurs!92!black] (hc) at (6.35,1.29) {New wordings get the same decision};
  \node[anchor=west, inner sep=0pt, font=\scriptsize, text=black!58] at ([xshift=0.35cm]hc.east) {right decision, \% of 240 wordings never seen in training};
  \def\barW{2.05}\def\bh{0.085}
  \def\xa{8.45}
  \node[anchor=base west, inner sep=0pt, font=\scriptsize, text=black!60] at (5.95,0.88) {about pitch: added};
  \draw[black!55, line width=0.45pt] (\xa,0.76) -- (\xa,0.14);
  \swbar{0.60}{97.1}{cOurs}{\footnotesize\bfseries 97.1}{\footnotesize same melody?}
  \swbar{0.30}{93.8}{cOurs}{\footnotesize\bfseries 93.8}{\footnotesize same chords?}
  \def\xa{14.40}
  \node[anchor=base west, inner sep=0pt, font=\scriptsize, text=black!60] at (11.90,0.88) {not about pitch: left out};
  \draw[black!55, line width=0.45pt] (\xa,0.76) -- (\xa,0.14);
  \swbar{0.60}{97.1}{cOurs}{\footnotesize\bfseries 97.1}{\footnotesize same instrument?}
  \swbar{0.30}{100.0}{cOurs}{\footnotesize\bfseries 100.0}{\footnotesize which clip is faster?}
\end{tikzpicture}
\caption{\textbf{The question decides what is added to the audio.} The switch reads only the question text. \textbf{(a)}~Why a switch is needed: the same real guitar recordings, with the side stream never added, always added in full (intervals and height), or set by the question (final models, means of three seeds). Never added, pitch questions stay at chance; always added, the timbre question loses 14 points. Set by the question, the model keeps both; chord questions then receive the intervals without the height. \textbf{(b)}~What the switch adds for each question seen in training, in three training runs. No label says which question needs which stream, yet every run adds the intervals alone where the answer is the same in any key, the intervals and the height where the answer changes with the key, and nothing where the question is not about pitch. \textbf{(c)}~On 240 wordings never seen in training the switch makes the same decision.}
\label{fig:switch}
\end{figure*}

\textbf{Why the switch must not read the audio.} Consider gating the injection from the audio tokens via $g_t = \sigma(\mathbf{w}^\top \text{LN}(\mathbf{e}_t^{\text{base}}) + b)$. First, on the same real recording, pitch and harmony questions demand $g_{\text{rel}} \approx 1$ whereas timbre and rhythm questions demand $g_{\text{rel}} \approx 0$: on final 7B weights, forcing both gates open $(1,1)$ degrades real timbre by $12\text{--}14$ points and transposed chords by $14$ points (by leaking key height $\mathbf{h}_t^{\text{abs}}$), whereas holding them shut $(0,0)$ drops melody and harmony to chance (Figure~\ref{fig:switch}a). Second, because pitch tasks train on four synthetic waveforms while general replay uses real speech and environmental audio, an audio-conditioned gate can lower its loss by detecting synthetic oscillators rather than pitch content, and such a gate closes the side stream on real music.

\textbf{Learning the switch without routing labels.} We eliminate audio-domain confounding by making the switch \emph{blind to audio}. Passing only the prompt text $q$ through the frozen base LLM (LoRA disabled) yields a question representation $\mathbf{u}(q) \in \mathbb{R}^{d_{\text{llm}}}$, mapped by a small gate head (an MLP with 32 hidden units) to gate logits $\boldsymbol{\alpha}(q) = (\alpha_{\text{rel}}, \alpha_{\text{abs}})$. Hard-Concrete sampling \citep{louizos2018learning}, stretched to $[-0.1, 1.0]$ ($\beta = 2/3$; stretched below $0$ only, so closed gates are exact zeros while open gates keep their gradient), produces exact zeros during training so LoRA cannot co-adapt to leaky gates, penalized by expected active probability:
\begin{equation}
\label{eq:sparse}
\mathcal{L}_{\text{sparse}}(q) = \sum_{c \in \{\text{rel}, \text{abs}\}} \lambda_c \, \sigma\!\left(\alpha_c(q) - \beta \ln\frac{-l}{r}\right).
\end{equation}

\textbf{Two steps: discover, then consolidate.} The switch trains with \emph{no routing labels}. For the first $6{,}500$ of the $8{,}500$ steps there is no sparsity penalty ($\lambda = 0$): the speech and sound items ($30\%$ of training, with the frozen model's own answer as target, $\text{KL}(p_{\text{base}} \| p_\theta)$) already drive the switch towards zero on questions that are not about pitch, while the relational tasks converge with the switch open; comparing two whole phrases is the last of them to emerge. The final $2{,}000$ steps add the Hard-Concrete penalty of Eq.~\eqref{eq:sparse}, which drives every decision toward $0$ or $1$. All three seeds on 7B arrive at the exact same task-level three-state assignment (Figure~\ref{fig:switch}b). To carry this self-discovered assignment beyond seen templates without human routing labels, we average the learned gate values by training task and fit an $L_2$-regularized linear read-out on the frozen base LLM's summary state of the question text using training and replay prompts alone (no benchmark prompts); because the discovered binary table and frozen LLM features are identical across runs, this deterministic read-out transfers cleanly to wordings never seen in training (Figure~\ref{fig:switch}c).

\section{Experiments}
\label{sec:exp}

\subsection{Setup}
\label{sec:setup}

\textbf{Training Data.} Both same-data SFT and \textbf{Pitch-RoPE} on Qwen2.5-Omni-7B train for $8{,}500$ steps (batch size $16$, LoRA $r=16, \alpha=32$ on LLM projections; base audio tower and LLM frozen, $3$ random seeds each) on synthetic audio generated \emph{solely from 4 elementary oscillators} (sine, sawtooth, square, and a fixed sung-vowel /a/ timbre) restricted to \textbf{3 middle octaves (MIDI 43--79)} at $A_4=440\text{ Hz}$ across 17 tasks (8 relational melody/harmony, 5 naming/register/count, 4 timbre/tempo retention), mixed with $30\%$ speech and environmental audio self-distillation replay (LibriSpeech, AISHELL-1, Clotho, Magpie spoken QA, decontaminated against all evaluation sets). \emph{Task training never uses a real musical recording, a soundfont, or an external music label.} We keep training to the three middle octaves on purpose: every other register is then a zero-shot test. The frozen pitch front end was pre-trained on single notes of the NSynth training split, whose instruments are disjoint from the 34 NSynth-valid test instruments. The whole task set is about 49k synthetic items.

\textbf{Backbones \& Benchmarks.} We apply the same architecture and hyperparameters to three native Audio-LLMs: Qwen2.5-Omni-7B \citep{xu2025qwen25omni}, Audio Flamingo 3 (AF3; \citealp{goel2025af3}), and Gemma 4 E4B \citep{gemma4_2026}. Zero-shot evaluation spans: (i) official FluidR3\_GM PitchBench \citep{pitchbench2026} (all 27 generated tasks, including the 12 core C+D relative pitch/harmony tasks and an exact 240-item head-to-head comparison against GPT-6.3 Astra with zero tool calls; Appendix~\ref{app:pb27}) and MusicListenBench (MLB; rendered MIDI and real acoustic GuitarSet recordings \citep{xi2018guitarset} across Melody, Harmony, Timbre, and Rhythm); (ii) unseen synthetic conditions (a lower register, MIDI 28--39; a higher register, MIDI 85--96; held-out timbres; detuning by $\pm 30\text{--}50\text{ cents}$; and rests of $6\text{--}9\text{ s}$ between phrases); and (iii) nine general speech/audio benchmarks (LibriSpeech \citep{panayotov2015librispeech}, FLEURS \citep{conneau2023fleurs}, MMAU \citep{sakshi2024mmau}, and VoiceBench \citep{chen2024voicebench}). Switch validation criteria were fixed before training without access to external test sets (Appendix~\ref{app:gates}).

\begin{table*}[t]
\centering
\caption{\textbf{Primary 3-seed zero-shot evaluation on Qwen2.5-Omni-7B} ($8{,}500$ steps for both same-data SFT and Pitch-RoPE, trained exclusively on 4 synthetic oscillators in MIDI 43--79 + $30\%$ speech/sound replay). Official FluidR3\_GM PitchBench reports the 12 core relative tasks (C+D) and 4 polyphonic harmony tasks (C1--C4; 18-task C+D+E: $\mathbf{54.1 \pm 1.7}$ vs.\ $37.9 \pm 0.8$; Appendix~\ref{app:pb27}). MLB Real covers both 300 clean items and 600 FLIP/STAY acoustic-perturbation items (AccFS). Remaining VoiceBench tasks (Refusal / IFEval): Base $95.2 / 38.5$, SFT $96.3 / 44.1$, Ours $96.1 / 43.1$. $\approx$: on par with SFT, the difference lying within sampling noise (one standard error is about $4$ points on 150-item MLB cells, $1.4$ on MMAU, $1.8$ on OBQA, and $0.5$ WER on the speech sets). Bold marks differences beyond sampling noise.}
\label{tab:main7b}
\resizebox{\textwidth}{!}{%
\begin{tabular}{lccccccccccccc}
\toprule
& \multicolumn{6}{c}{\textbf{External Zero-Shot Pitch \& Music Benchmarks (\up)}} & \multicolumn{2}{c}{\textbf{Unseen OOD (\up)}} & \multicolumn{5}{c}{\textbf{General Speech \& Audio Alignment Check}} \\
\cmidrule(lr){2-7} \cmidrule(lr){8-9} \cmidrule(lr){10-14}
\textbf{Method (Qwen2.5-Omni-7B)} & \textbf{PB Rel} & \textbf{PB Harm} & \textbf{MLB Real} & \textbf{MLB Real} & \textbf{MLB Real} & \textbf{MLB Rend} & \textbf{OOD Low} & \textbf{OOD} & \textbf{LS Clean /} & \textbf{FLEURS} & \textbf{MMAU} & \textbf{VB} & \textbf{VB} \\
& \textbf{(12 Tasks)} & \textbf{(4 Tasks)} & \textbf{Clean M / H} & \textbf{AccFS M / H} & \textbf{Tim / Rhy} & \textbf{Mel / Har} & \textbf{Register} & \textbf{Timbre} & \textbf{Other WER \down} & \textbf{en / zh \down} & \textbf{(\up)} & \textbf{OBQA \up} & \textbf{MMSU \up} \\
\midrule
Frozen Base Model & 18.3 & 8.1 & 44.0 / 54.0 & 47.3 / 50.7 & 70.0 / 56.0 & 69.2 / 75.6 & 15.7 & 17.7 & 17.5 / 23.7 & 12.6 / 8.7 & 72.3 & 80.2 & 56.0 \\
Same-Data SFT (8.5k, 3 seeds) & 36.3 {\scriptsize$\pm$1.0} & 23.2 {\scriptsize$\pm$0.7} & 56.9 / 56.4 & 52.8 / 60.7 & 81.4 / 59.3 & 100.0 / 58.8 & 44.0 {\scriptsize$\pm$1.2} & 70.2 {\scriptsize$\pm$0.7} & 3.7 / 6.5 & 7.2 / 8.7 & 76.9 & 84.2 & 56.6 \\
\rowcolor{cRow}\textbf{Pitch-RoPE} (8.5k, 3 seeds) & \textbf{51.9 {\scriptsize$\pm$2.5}} & \textbf{53.5 {\scriptsize$\pm$4.4}} & \textbf{82.9} / \textbf{83.1} & \textbf{77.1} / \textbf{79.2} & 79.8 / 62.9 & 99.2 / \textbf{97.1} & \textbf{87.0 {\scriptsize$\pm$1.6}} & \textbf{91.2 {\scriptsize$\pm$1.4}} & 3.1 / 6.5 & 7.1 / 8.8 & 75.9 & 83.5 & 57.1 \\
\midrule
\emph{$\Delta$ vs.\ Same-Data SFT} & \textcolor{cOurs}{\textbf{+15.6}} & \textcolor{cOurs}{\textbf{+30.3}} & \textcolor{cOurs}{\textbf{+26.0}} / \textcolor{cOurs}{\textbf{+26.7}} & \textcolor{cOurs}{\textbf{+24.3}} / \textcolor{cOurs}{\textbf{+18.5}} & $\approx$ / $+3.6$ & $\approx$ / \textcolor{cOurs}{\textbf{+38.3}} & \textcolor{cOurs}{\textbf{+43.0}} & \textcolor{cOurs}{\textbf{+21.0}} & $\approx$ / $\approx$ & $\approx$ / $\approx$ & $\approx$ & $\approx$ & $\approx$ \\
\bottomrule
\end{tabular}%
}
\vspace{-4pt}
\end{table*}

\subsection{Main Results}
\label{sec:results_7b}

\textbf{Pitch-RoPE surpasses every evaluated Audio-LLM on PitchBench relative pitch and harmony while matched SFT stalls.} Table~\ref{tab:main7b} and Table~\ref{tab:frontier_pb} report our 3-seed comparison on Qwen2.5-Omni-7B. While same-data SFT saturates in-register rendered melodies ($100.0\%$), it stalls at $36.3\%$ on PitchBench's 12 relative tasks and $23.2\%$ on 4-task harmony ($12.9\%$ on C3). Under the \emph{exact same synthetic data and 8,500 steps}, \textbf{Pitch-RoPE} raises 12-task relative pitch to \textbf{51.9\% $\pm$ 2.5\% (+15.6)}, exceeding the published Qwen-3.5 Omni Plus ($40.4\%$) and Gemini 3.1 Pro ($29.2\%$) results \citep{pitchbench2026}, and lifts 4-task harmony to \textbf{53.5\% $\pm$ 4.4\% (+30.3)}, nearly $5\times$ Qwen-3.5 Omni Plus ($10.9\%$). Whereas frontier models ingest web-scale real audio and music yet stall below $20\%$ on intervals and chord quality (D6, C2, C3), Pitch-RoPE reaches $51.9\%$ relative pitch and $93.6\%$ interval recognition from roughly $49\text{k}$ procedural clips synthesized from four basic waveforms in three octaves, a regime where both matched same-data SFT ($36.3\%$) and the model without pitch geometry ($37.6\%$) plateau. On the exact 240 official items evaluated on GPT-6.3 Astra, Pitch-RoPE leads by \textbf{+78.9} on D6 ($92.2\%$ vs.\ $13.3\%$), \textbf{+46.6} on C2 ($58.3\%$ vs.\ $11.7\%$), \textbf{+46.7} on C3 ($56.7\%$ vs.\ $10.0\%$), and \textbf{+7.2} on D3 ($62.2\%$ vs.\ $55.0\%$).

\begin{table}[t]
\centering
\caption{\textbf{Official FluidR3\_GM PitchBench comparison} \citep{pitchbench2026}. Top ($^\ddagger$): published zero-shot Audio-LLMs. Middle ($^*$): head-to-head on the \emph{exact same 240 official items} ($N=60$/task; GPT-6.3 Astra with no tools; SFT and ours: three seeds). Bottom ($^\S$): full official default sample. \emph{+ No Geometry}: our side stream without the geometry, same front end, data and schedule, at step 6,500 (Table~\ref{tab:ablations}).}
\label{tab:frontier_pb}
\footnotesize
\setlength{\tabcolsep}{5pt}
\begin{tabular}{@{}lcccc@{}}
\toprule
\textbf{Model} & \textbf{D6} & \textbf{D3} & \textbf{C2} & \textbf{C3} \\
 & \textbf{Int.} & \textbf{Cont.} & \textbf{Dyad} & \textbf{Chord} \\
\midrule
Qwen-3.5 Omni Plus$^\ddagger$ & 15.7 & 15.6 & 9.1 & 13.0 \\
Qwen-3.5 Omni Flash$^\ddagger$ & 14.0 & 13.3 & 10.3 & 11.5 \\
Gemini 3.1 Pro$^\ddagger$ & 19.5 & 15.0 & 6.9 & 13.0 \\
\midrule
GPT-6.3 Astra$^*$ & 13.3 & 55.0 & 11.7 & 10.0 \\
Qwen2.5-Omni-7B Base$^*$ & 6.7 & 1.7 & 3.3 & 10.0 \\
\quad + Same-Data SFT$^*$ & 40.0 & 42.2 & 22.8 & 13.9 \\
\quad + No Geometry$^*$ & 52.8 & 57.8 & 17.8 & 14.4 \\
\rowcolor{cRow}\quad + \textbf{Pitch-RoPE}$^*$ & \textbf{92.2} & \textbf{62.2} & \textbf{58.3} & \textbf{56.7} \\
\midrule
Qwen2.5-Omni-7B Base$^\S$ & 7.6 & 0.0 & 5.6 & 10.4 \\
Same-Data SFT$^\S$ & 46.3 & 38.5 & 24.5 & 12.9 \\
\rowcolor{cRow}\textbf{Pitch-RoPE}$^\S$ & \textbf{93.6} & \textbf{58.5} & \textbf{58.9} & \textbf{57.8} \\
\bottomrule
\end{tabular}
\vspace{-5pt}
\end{table}

\textbf{Note naming is near ceiling in the trained register and extends by pitch class to all 88 keys.} Training answers name notes only within MIDI 43--79. There, Pitch-RoPE names isolated notes at \textbf{99.1\%} (A1), across timbres at \textbf{99.5\%} (A2), under audio effects at \textbf{96.4\%} (E1), and under background noise at \textbf{85.7\%} (E2, vs.\ $36.9\%$ for SFT). Beyond it, pitch-class naming extrapolates zero-shot across all 88 keys at \textbf{82\%--95\%} (\textbf{84\%} below MIDI 43 vs.\ $25\%$ for SFT; Appendix~\ref{app:pb27}).

\textbf{Robust zero-shot transfer across 900 real guitar items, unseen octaves, and microtonal detuning.} Pitch-RoPE boosts unseen low registers from $44.0\%$ to \textbf{87.0\%} (\textbf{+43.0}), held-out timbres to \textbf{91.2\%} (\textbf{+21.0}), detuned audio to \textbf{97.1\%} (\textbf{+24.3}), $6\text{--}9\text{ s}$ gaps to \textbf{99.2\%}, and rendered MLB harmony from $58.8\%$ to \textbf{97.1\%} (\textbf{+38.3}; AccFS from $58.3\%$ to \textbf{90.3\%}). On real GuitarSet recordings, gains hold across both the 300 clean items (\textbf{82.9\%} Melody, \textbf{+26.0}; \textbf{83.1\%} Harmony, \textbf{+26.7}; GPT-6.3 Astra scores $70.0\%$ and $72.7\%$ on the same clips without tools) and the 600-item FLIP/STAY acoustic-perturbation suite (\textbf{77.1\%} Melody AccFS vs.\ $52.8\%$ SFT, \textbf{+24.3}; \textbf{79.2\%} Harmony AccFS vs.\ $60.7\%$ SFT, \textbf{+18.5}). On 34 instruments of the official NSynth-valid split, which appear nowhere in our training of the pitch front end or of the language model, eight relational tasks reach \textbf{86.0\% $\pm$ 1.2\%} against $54.5\% \pm 1.1\%$ for same-data SFT and $14.2\%$ for the released model (1,440 clips), with every seed above $84\%$ (Table~\ref{tab:zs34}). Even when the second melody is transposed, Pitch-RoPE recognizes it as the same melody on $88.2\%$ of such pairs, against $71.3\%$ for SFT (Table~\ref{tab:zs34}). All of this comes with no speech or general audio degradation beyond sampling noise on nine benchmarks: there, and on real timbre questions, our model is on par with same-data SFT, every difference lying within sampling noise (Table~\ref{tab:main7b}).

\begin{figure}[t]
\centering
\pgfdeclarelayer{background}\pgfdeclarelayer{labels}\pgfsetlayers{background,main,labels}%
\begin{tikzpicture}[x=1cm, y=1cm]
  \def\xl{0}\def\xr{8.25}\def\xa{3.22}\def\barW{4.30}\def\bh{0.082}
  \useasboundingbox (0,-0.12) rectangle (8.25,7.06);
  \newcommand{\gmbar}[5]{%
    \pgfmathsetmacro{\xe}{\xa + \barW*#2/100}%
    \fill[#3] (\xa,#1-\bh) -- (\xe-0.05,#1-\bh) arc[start angle=-90, end angle=0, radius=0.05]
              -- (\xe,#1+\bh-0.05) arc[start angle=0, end angle=90, radius=0.05] -- (\xa,#1+\bh) -- cycle;
    \begin{pgfonlayer}{labels}\node[anchor=west, inner sep=0.8pt, fill=white, text=black!88] at (\xe+0.07,#1) {#4};\end{pgfonlayer}%
    \node[anchor=east, inner sep=0pt, text=black!85] at (\xa-0.14,#1) {#5};%
  }
  \newcommand{\gmgroup}[8]{%
    \node[anchor=base west, inner sep=0pt, font=\footnotesize, text=black!60] at (\xl,#1) {\textbf{\textcolor{black!90}{#2}}\quad #3};
    \node[anchor=base east, inner sep=0pt, font=\scriptsize, text=black!50] at (\xr,#1) {#4};
    \ifdim #5pt>0pt \pgfmathsetmacro{\xch}{\xa + \barW*#5/100}\fill[black!15] (\xa,#1-0.16) rectangle (\xch,#1-0.92);\fi
    \gmbar{#1-0.30}{#6}{cOurs!24}{\scriptsize #6}{\scriptsize + SFT}
    \gmbar{#1-0.54}{#7}{cOurs!44}{\scriptsize #7}{\scriptsize + side stream, no geometry}
    \gmbar{#1-0.78}{#8}{cOurs}{\footnotesize\bfseries #8}{\scriptsize\bfseries + Pitch-RoPE}
    \draw[black!55, line width=0.45pt] (\xa,#1-0.16) -- (\xa,#1-0.92);
    \ifdim #5pt>0pt \pgfmathsetmacro{\xch}{\xa + \barW*#5/100}\draw[black!78, line width=0.75pt, dash pattern=on 2.2pt off 1.3pt] (\xch,#1-0.16) -- (\xch,#1-0.92);\fi
  }
  \draw[black!32, line width=0.4pt] (\xl,6.96) -- (\xr,6.96);
  \node[anchor=west, inner sep=0pt, font=\footnotesize\bfseries, text=cOurs!92!black] at (\xl,6.73) {Without the geometry, the gain is gone: correct, \%};
  \node[anchor=west, inner sep=0pt, font=\scriptsize, text=black!58] at (\xl,6.43) {same 7B model and training set; three seeds; grey band: the score of random guessing};
  \gmgroup{5.94}{How far apart?}{two notes in a row}{PitchBench}{4}{46.3}{55.4}{93.5}
  \gmgroup{4.72}{How far apart?}{two notes at once}{PitchBench}{8.3}{24.5}{20.4}{57.9}
  \gmgroup{3.50}{Which kind of chord?}{ten kinds}{PitchBench}{10}{12.9}{14.6}{56.1}
  \gmgroup{2.28}{Eight relation questions}{34 unseen instruments}{NSynth}{-1}{54.5}{57.2}{85.5}
  \gmgroup{1.06}{Same chords?}{real guitar recordings}{MusicListenBench}{50}{56.4}{57.8}{83.1}
\end{tikzpicture}
\caption{\textbf{The gain comes from the geometry.} Three versions of the same 7B model, trained on the same data. \emph{+ SFT}: fine-tuned with no side stream. \emph{+ side stream, no geometry}: the side stream with the same pitch front end and layers, but with the pitch rotations set to zero and the bispectrum removed. \emph{+ Pitch-RoPE}: the full side stream. Without its geometry the side stream scores close to SFT; with it, 25 to 42 points higher. The two side-stream models are compared at step 6,500 and SFT at its final step; three seeds each.}
\label{fig:geometry}
\end{figure}
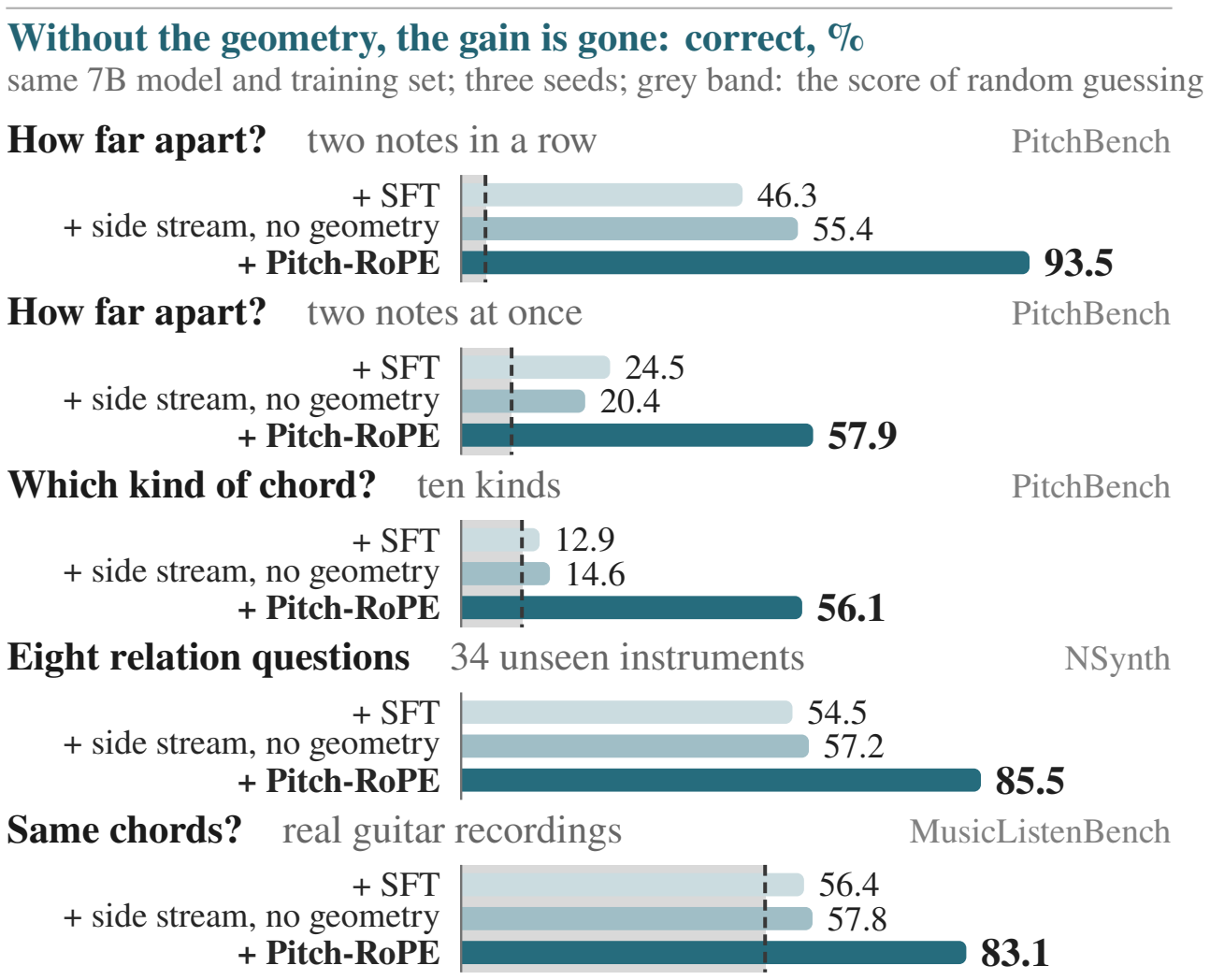

\subsection{Ablations}
\label{sec:ablations}

\begin{table*}[t]
\centering
\caption{\textbf{Geometry ablation on Qwen2.5-Omni-7B, matched step and seeds.} Both models share the pitch front end, the 4-layer Transformer, the question switch, data and schedule; \emph{w/o Pitch Geometry} zeroes the log-frequency rotations and removes the bispectrum. Both are compared at step 6,500, three seeds each; the final model and same-data SFT are shown for reference. PitchBench: official full sample (C+D: 12 relative tasks; C: 4 harmony tasks); 34 unseen instruments: eight relational tasks on NSynth-valid; MLB: MusicListenBench.}
\label{tab:ablations}
\small
\begin{tabular}{@{}lcccccccc@{}}
\toprule
& \multicolumn{4}{c}{\textbf{PitchBench}} & \textbf{34 unseen} & \multicolumn{3}{c}{\textbf{MLB}} \\
\cmidrule(lr){2-5}\cmidrule(lr){7-9}
\textbf{7B variant (3 seeds)} & \textbf{C+D} & \textbf{C} & \textbf{C2} & \textbf{C3} & \textbf{instruments} & \textbf{Real mel.} & \textbf{Real harm.} & \textbf{Rendered harm.} \\
\midrule
\rowcolor{cRow}\textbf{Pitch-RoPE}, final & \textbf{51.9} & \textbf{53.5} & \textbf{58.9} & \textbf{57.8} & \textbf{86.0} & \textbf{82.9} & \textbf{83.1} & \textbf{97.1} \\
\midrule
Pitch-RoPE, step 6.5k & 51.8 & 52.8 & 57.9 & 56.1 & 85.5 & 80.9 & 83.1 & 95.7 \\
w/o Pitch Geometry, step 6.5k & \textcolor{cClosed!95!black}{37.6} & \textcolor{cClosed!95!black}{29.2} & \textcolor{cClosed!95!black}{20.4} & \textcolor{cClosed!95!black}{14.6} & \textcolor{cClosed!95!black}{57.2} & \textcolor{cClosed!95!black}{59.6} & \textcolor{cClosed!95!black}{57.8} & \textcolor{cClosed!95!black}{62.1} \\
\emph{$\Delta$ geometry} & \textcolor{cOurs}{\textbf{+14.2}} & \textcolor{cOurs}{\textbf{+23.6}} & \textcolor{cOurs}{\textbf{+37.5}} & \textcolor{cOurs}{\textbf{+41.5}} & \textcolor{cOurs}{\textbf{+28.3}} & \textcolor{cOurs}{\textbf{+21.3}} & \textcolor{cOurs}{\textbf{+25.3}} & \textcolor{cOurs}{\textbf{+33.6}} \\
\midrule
Same-Data SFT & 36.3 & 23.2 & 24.5 & 12.9 & 54.5 & 56.9 & 56.4 & 58.8 \\
\bottomrule
\end{tabular}
\vspace{-5pt}
\end{table*}

Table~\ref{tab:ablations} and Figure~\ref{fig:geometry} show what the geometry contributes:

\textbf{Removing the pitch geometry collapses chord, interval and unseen-instrument perception, even with the identical pitch front end.} Could our gains simply come from giving the LLM explicit $f_0$ and salience features from the pitch front end? \emph{w/o Pitch Geometry} keeps the same front end, 4-layer temporal-RoPE Transformer, parameter count, shortcut suppression, question switch, data, and schedule, passing $\log_2 f_0$ and 192-bin salience as Euclidean inputs with pitch rotations zeroed and the bispectrum removed. We compare both side-stream models at step $6{,}500$, the end of the $\lambda = 0$ representation-learning phase (prior to switch sparsification, where Pitch-RoPE already reaches $51.8\%$ vs.\ $51.9\%$ final), under the identical consolidated question switch across three seeds each (Table~\ref{tab:ablations}). In-distribution, \emph{w/o Pitch Geometry} fully converges to $93.3\%\text{--}100.0\%$ on note naming and single-phrase intervals, transposition, and contour, confirming ample capacity, yet stalls near chance on cross-phrase melody and progression comparison ($52.7\%$ and $52.0\%$) and polyphonic chords. Externally, it loses \textbf{28.3 points} on the 34 unseen instruments ($57.2\%$ vs.\ $85.5\%$), \textbf{23.6 points} on PitchBench harmony ($29.2\%$ vs.\ $52.8\%$), and \textbf{21--34 points} on real and rendered MLB melody and harmony, falling to $20.4\%$ on C2 dyads and $14.6\%$ on C3 chord quality (vs.\ $57.9\%$ and $56.1\%$), back to the level of same-data SFT on the 12 relative tasks ($37.6\%$ vs.\ $36.3\%$). Thus, the gain comes from the log-frequency geometry and the bispectral invariants, not from extracting pitch. Within the geometry, the bispectrum carries chord quality: muting the 42-d chroma bispectrum drops 10-way chord recognition from $97\%$ to $36\%\text{--}54\%$ (Proposition~\ref{prop:bispectrum}).

\textbf{The question switch keeps pitch and timbre on the same recordings.} On the final 7B models, forcing both gates open $(1,1)$ costs $12\text{--}14$ points on real guitar timbre and transposed chords (by injecting unwanted key height), whereas holding them shut $(0,0)$ drops melody and harmony to chance (Figure~\ref{fig:switch}a). Set from the question text, the three-state switch gives \textbf{82.9\%} on real melody, with every seed above $80\%$, and \textbf{83.1\%} on real harmony via $(1,0)$, while timbre and tempo questions receive no injection via $(0,0)$.

\subsection{Other Backbones}
\label{sec:cross_family}

\begin{table}[t]
\centering
\caption{\textbf{The same recipe on two further backbones} (single seed). Both use the 7B recipe unchanged: no learning rate, schedule or loss weight was tuned per backbone. \emph{+ SFT}: same-data fine-tuning for the same $8{,}500$ steps. PitchBench: official full sample. Real guitar: MusicListenBench melody / harmony.}
\label{tab:cross}
\small
\setlength{\tabcolsep}{4pt}
\begin{tabular}{@{}llcccc@{}}
\toprule
& & \multicolumn{3}{c}{\textbf{PitchBench}} & \textbf{Real guitar} \\
\cmidrule(lr){3-5}
\textbf{Backbone} & & \textbf{D6} & \textbf{C2} & \textbf{C3} & \textbf{Mel / Har} \\
\midrule
\multirow{3}{*}{\shortstack[l]{\textbf{Audio}\\\textbf{Flamingo 3}}}
 & Released & 4.2 & 4.3 & 15.6 & 51 / 50 \\
 & + SFT & 5.1 & 12.5 & 12.5 & 48 / 50 \\
 & \cellcolor{cRow}\textbf{+ Pitch-RoPE} & \cellcolor{cRow}\textbf{67.4} & \cellcolor{cRow}\textbf{66.4} & \cellcolor{cRow}\textbf{56.2} & \cellcolor{cRow}\textbf{61} / 50 \\
\midrule
\multirow{3}{*}{\shortstack[l]{\textbf{Gemma 4}\\\textbf{E4B}}}
 & Released & 4.2 & 8.2 & 7.8 & 53 / 51 \\
 & + SFT & 10.6 & 13.4 & 10.4 & 51 / 50 \\
 & \cellcolor{cRow}\textbf{+ Pitch-RoPE} & \cellcolor{cRow}\textbf{95.3} & \cellcolor{cRow}\textbf{80.6} & \cellcolor{cRow}\textbf{56.2} & \cellcolor{cRow}51 / \textbf{83} \\
\bottomrule
\end{tabular}
\vspace{-5pt}
\end{table}

\textbf{The geometry transfers to other audio encoders without retuning.} Table~\ref{tab:cross} applies the 7B recipe unchanged to Audio Flamingo 3 (a Whisper-based encoder) and Gemma 4 E4B (a USM-Conformer encoder). On both, same-data SFT leaves intervals and chord quality between $5\%$ and $13\%$, at the level of the released model. Pitch-RoPE lifts melodic intervals (D6) to \textbf{67.4\%} and \textbf{95.3\%}, harmonic intervals (C2) to \textbf{66.4\%} and \textbf{80.6\%} (exceeding 7B's $58.9\%$ on the 4B Gemma 4 backbone), and chord quality (C3) to \textbf{56.2\%} on both, \textbf{44 to 85 points} above SFT. Comparing two whole phrases is the last relational skill to emerge in training (\S\ref{sec:switch}). Within the transferred $8{,}500$-step schedule it emerges for harmony on Gemma 4 (\textbf{83\%} on real guitar chords, surpassing GPT-6.3 Astra's $72.7\%$) and for melody on Audio Flamingo 3 (\textbf{61\%} vs.\ $48\%$ SFT), with no per-backbone tuning.

\section{Discussion}
\label{sec:applicability}

\textbf{No Added Context.} Pitch-RoPE fuses geometry \emph{in-place} onto the 25 Hz audio tokens (\textbf{0 extra tokens}, $<2\%$ parameters), so context length and KV-cache are unchanged, while raw timbre and prosody stay in $\mathbf{e}_t^{\text{base}}$.

\textbf{Training without music recordings, preserving frozen base weights.} Task training uses four synthetic waveforms and no music recording; the base audio encoder and base LLM weights stay frozen, and the switch keeps the side stream off for speech and general audio while replay self-distillation aligns the lightweight adapter, upgrading a backbone without modifying its base weights or collecting labeled music corpora.

\textbf{Beyond pitch.} The construction is general: choose the coordinate in which the relation a task depends on becomes a translation, and encode it by rotation. Time (tempo-invariant rhythm) and direction (spatial audio) are natural next coordinates.

\section{Conclusion}
\label{sec:conclusion}

Frontier native Audio-LLMs hear isolated notes yet miss melodies and harmony because standard spectral tokenizers break log-frequency translation symmetry. Uniting \textbf{Paired-Value Pitch-RoPE} and the \textbf{3rd-order Chroma Bispectrum} with \textbf{shortcut suppression} and \textbf{audio-blind question routing}, \textbf{Pitch-RoPE} gives zero-shot interval, chord, unseen-register, and real-recording musical reasoning from task training on four synthetic oscillators alone, adding no context tokens and no speech degradation beyond sampling noise.

\clearpage
\bibliographystyle{abbrvnat}
\bibliography{references}

\clearpage
\appendix

\section{PitchBench Groups and Note Naming by Register}
\label{app:pb27}

We follow the official FluidR3\_GM PitchBench protocol \citep{pitchbench2026} (default sample, official metrics, unweighted task averaging within each group). On the 12 relative pitch and harmony tasks (C+D), \textbf{Pitch-RoPE} reaches $\mathbf{51.9\% \pm 2.5\%}$ against $36.3\% \pm 1.0\%$ for matched same-data SFT ($+15.6$); on the 4 polyphonic harmony tasks (C) $\mathbf{53.5\% \pm 4.4\%}$ against $23.2\% \pm 0.7\%$ ($+30.3$); and on the 18 relative and acoustic-robustness tasks (C+D+E) $\mathbf{54.1\% \pm 1.7\%}$ against $37.9\% \pm 0.8\%$ ($+16.2$). Gains concentrate on the relational interval, chord and contour tasks the method targets (C1--C4, D3, D6; D6, D3, C2 and C3 in Table~\ref{tab:frontier_pb}).

All training answers name notes within MIDI 43--79; outside this range, SFT and Pitch-RoPE alike answer with the pitch class. We therefore report octave-qualified naming within MIDI 43--79 and pitch-class naming beyond it. Across all single-note robustness tasks within MIDI 43--79 ($60\%\text{--}80\%$ of items), Pitch-RoPE achieves \textbf{99.1\%} (A1, vs.\ $88.3\%$ SFT / $74.3\%$ Base), \textbf{99.5\%} (A2 timbres, vs.\ $84.0\%$ / $58.6\%$), \textbf{94.1\%} (A3, vs.\ $63.5\%$ / $53.7\%$), \textbf{96.4\%} (E1 effects, vs.\ $77.6\%$ / $54.8\%$), \textbf{85.7\%} (E2 background noise, vs.\ $36.9\%$ SFT / $28.6\%$ Base), \textbf{100.0\%} (E3), \textbf{97.9\%} (E4), and \textbf{97.8\%} (D7a). Moreover, when scored on \emph{pitch class without octave}, our periodic Fourier height basis extrapolates zero-shot to the unseen bass register at \textbf{84\%} (vs.\ $25\%$ for same-data SFT).

\section{Pre-specified Switch Criteria and Unseen Wordings}
\label{app:gates}

To prevent post-hoc selection on external test sets, seven validation checks were fixed before training:
(1)~\emph{Replay silence}: $g_{\text{rel}}, g_{\text{abs}} \le 0.10$ on held-out speech/sound queries;
(2)~\emph{Relational activation}: mean $g_{\text{rel}} \ge 0.80$ across held-out templates ($3$ unseen phrasings/task) over the $8$ relational tasks;
(3)~\emph{Naming activation}: mean $g_{\text{abs}} \ge 0.70$ on held-out naming templates;
(4)~\emph{Music non-pitch silence}: mean $g_{\text{rel}} \le 0.20$ on held-out timbre and rhythm templates;
(5)~\emph{Relational height decoupling}: mean $g_{\text{abs}} \le 0.25$ on relational templates;
(6)~\emph{Height invariance}: $<1.0\%$ accuracy drop on relational tasks when zeroing $\mathbf{h}_t^{\text{abs}}$ at inference; and
(7)~\emph{General retention}: no statistically significant degradation on speech/audio validation.

All three 7B seeds meet all seven criteria. Steps $0\text{--}6{,}500$ use $\lambda = 0$; for steps $6{,}500\text{--}8{,}500$ (after relational convergence) the gate head is re-initialized from a neutral state under Eq.~\eqref{eq:sparse} with cosine LR $10^{-3}$ to $10^{-4}$. An $L_2$-regularized linear read-out fitted on the frozen base LLM's summary state (\emph{``Question: \{q\} / What is the listener asked to judge here?\ In a few words:''}) using training and replay prompts alone opens on $97.1\%$ and $93.8\%$ of unseen melody and chord comparison wordings and stays shut on timbre and tempo ($2.9\%$ and $0.0\%$ active; $N=240$, Figure~\ref{fig:switch}c).

\begin{table}[t]
\centering
\caption{\textbf{34 real instruments that appear nowhere in our training} (official NSynth-valid split; 1,440 clips; Qwen2.5-Omni-7B; SFT and ours: means of three seeds). All task training uses four synthetic waveforms. \emph{Chord note naming} counts an answer as correct only when every note of the chord is named exactly.}
\label{tab:zs34}
\footnotesize
\setlength{\tabcolsep}{4pt}
\begin{tabular}{@{}lccc@{}}
\toprule
\textbf{Task} & \textbf{Released} & \textbf{+ SFT} & \textbf{+ Pitch-RoPE} \\
\midrule
Melodic interval & 2.5 & 70.3 & \textbf{96.7} \\
Melodic contour & 0.0 & 52.2 & \textbf{96.9} \\
Same melody? & 52.5 & 71.7 & \textbf{93.6} \\
\quad second melody transposed & 0.0 & 71.3 & \textbf{88.2} \\
Transposition distance & 0.0 & 89.1 & \textbf{97.5} \\
Harmonic interval & 0.0 & 27.2 & \textbf{81.4} \\
Chord quality & 0.0 & 16.7 & \textbf{69.5} \\
Polyphonic note count & 15.0 & 52.5 & \textbf{66.7} \\
Same chord progression? & 43.3 & 56.4 & \textbf{86.1} \\
\midrule
\rowcolor{cRow}\textbf{Mean, eight relational tasks} & 14.2 & 54.5 {\scriptsize$\pm$1.1} & \textbf{86.0 {\scriptsize$\pm$1.2}} \\
\midrule
Note naming & 0.0 & 84.2 & \textbf{97.8} \\
Melody note naming & 0.0 & 54.7 & \textbf{94.5} \\
Chord note naming & 0.0 & 3.6 & \textbf{33.0} \\
\bottomrule
\end{tabular}
\vspace{-5pt}
\end{table}

\section{GPT-6.3 Astra Details and Perturbed Recordings}
\label{app:voicing}

\textbf{GPT-6.3 Astra Zero-Tool Evaluation Details.} Each of the 240 balanced official FluidR3\_GM items ($60$ per task across D6, C2, C3, D3) was evaluated in an isolated fresh session via native audio input with high reasoning effort, official PitchBench prompts and parsers, and verified zero external tool calls ($0/240$). Two granular patterns reinforce Figure~\ref{fig:teaser}:
\begin{itemize}[leftmargin=1.25em, itemsep=1.5pt, topsep=2pt]
  \item \textbf{Contour accuracy falls with melody length on D3:} While GPT-6.3 Astra averages $55.0\%$ overall on D3, accuracy stratified by melody length (PitchBench's number of transitions between consecutive notes) drops sharply from \textbf{80.0\%} on 3-note melodies (2 melodic intervals) to \textbf{53.3\%} on 4-note (3 intervals), \textbf{53.3\%} on 6-note (5 intervals), and \textbf{33.3\%} on 8-note melodies (7 intervals), showing that two-note directional hearing does not compose into the hearing of a melody.
  \item \textbf{No major / minor distinction on C3:} Across 60 balanced 10-way chord items, GPT-6.3 Astra scores \textbf{10.0\%}, the chance level for ten classes: $0\%$ on major, $33.3\%$ on minor, $0\%$ on diminished, $16.7\%$ on augmented, $0\%$ on sus2, $0\%$ on sus4, $16.7\%$ on maj7, $0\%$ on min7, $33.3\%$ on dom7, and $0\%$ on m7b5.
\end{itemize}

\textbf{Perturbation Breakdown (MLB FLIP/STAY).} Across MusicListenBench's 600 perturbed real guitar items ($300$ Melody + $300$ Harmony across EQ, hiss, room reverb, and transposition), Pitch-RoPE lifts 3-seed AccFS from $52.8\%$ to $\mathbf{77.1\%}$ on Melody ($+24.3$) and from $60.7\%$ to $\mathbf{79.2\%}$ on Harmony ($+18.5$), and on the rendered counterparts reaches $\mathbf{90.3\%}$ on Harmony against $58.3\%$ for same-data SFT.

\end{document}